\documentclass[
  aps,
  prl,
  twocolumn,
  superscriptaddress,
  amsmath,
  amssymb,
  nofootinbib,
  floatfix,
  longbibliography,
  10pt
]{revtex4-2}
\usepackage{graphicx}
\usepackage{amsmath}
\usepackage{amsfonts,amssymb,mathtools}
\usepackage{physics}
\usepackage{amsthm}
\usepackage{microtype}
\usepackage[dvipsnames]{xcolor}
\usepackage{tikz}
\theoremstyle{plain}
\newtheorem{thm}{Theorem}
\newtheorem{cor}{Corollary}

\DeclareMathOperator{\Hom}{Hom}
\DeclareMathOperator{\diag}{diag}
\DeclareMathOperator{\supp}{supp}
\newcommand{\Z}{\mathbb{Z}}
\newcommand{\R}{\mathbb{R}}
\newcommand{\C}{\mathbb{C}}
\newcommand{\TT}{\mathbb{T}}
\newcommand{\UU}{\mathrm{U}(1)}
\newcommand{\Hc}{\mathcal{H}_{\mathrm{c}}}
\newcommand{\Hphys}{\mathcal{H}_{\mathrm{p}}}
\newcommand{\MD}{\mathcal{Q}_{\mathrm{supp}}}
\newcommand{\MG}{\mathcal{Q}_{\mathrm{conn}}}
\newcommand{\MQ}{\mathcal{Q}}
\renewcommand{\dd}{d_{\mathrm{diag}}}
\newcommand{\I}{n\times|V|}
\newcommand{\Lg}{\mathcal{L}}
\newcommand{\Trv}{\mathcal{I}}
\newcommand{\Lall}{\mathcal{L}_{\mathrm{T}}}
\newcommand{\Iall}{\mathcal{I}_{\mathrm{T}}}
\newtheorem{slem}{Lemma}
\newtheorem{sprop}[slem]{Proposition}
\newtheorem{scor}[slem]{Corollary}

\DeclareMathOperator{\spn}{span}
\newcommand{\Dk}[2]{\ket*{D^{#1}_{#2}}}

\usepackage[hypertexnames=false]{hyperref}
\hypersetup{colorlinks=true,linkcolor=Violet,citecolor=OliveGreen,urlcolor=Magenta}

\begin{document}

\makeatletter
\def\paragraph{\@startsection{paragraph}{4}{\parindent}{\z@}{-0.01pt}{\normalfont\normalsize\itshape}}
\makeatother
\newcommand{\papertitle}{Structure theorem and angle bound for transversal gates of quantum codes}
\title{\papertitle}

\author{Koki Ehara}
\email{kokieha0331@g.ecc.u-tokyo.ac.jp}
\affiliation{Department of Basic Science, The University of Tokyo, Tokyo, Japan}

\author{Junichi Haruna}
\email{j.haruna1111@gmail.com}
\affiliation{Graduate School of Informatics, Kyoto University, Sakyo-ku, Kyoto, 606-8501, Japan}
\affiliation{Center for Quantum Information and Quantum Biology, University of Osaka, Japan}

\begin{abstract}
For every quantum code on a finite-dimensional Hilbert space, we show that the group of logical actions of the transversal diagonal gates is the Pontryagin dual of a quotient of two integer lattices determined by the code projector.
The logical actions of all transversal gates form a finite group exactly when every sum of single-qudit Hermitian operators preserving the code is detectable, which strengthens the Eastin--Knill theorem.
We derive a tight lower bound on the total rotation angle of a transversal diagonal gate in terms of its logical phase difference and the diagonal distance.\end{abstract}

\maketitle

\paragraph{Introduction.}---%
Transversal gates~\cite{Shor1996,Gottesman1998,EK2009} act independently on the physical qudits of a quantum code, and therefore they do not spread errors within a code block.
Their power is limited by the Eastin--Knill theorem~\cite{EK2009}, which states that the transversal logical gates of a code that detects all single-qudit errors form a finite group up to a global phase.
Which logical gates a given code admits, and how this is related to its error-correcting capability, is a central question in fault-tolerant quantum computation.

For qubit Calderbank--Shor--Steane (CSS) and stabilizer codes, the transversal diagonal logical gates have been extensively studied~\cite{Haruna2026,EH2026,WQB2023,CLMRS2026,HLC2022,AJ2016,RCNP2020}.
For these codes, a transversal non-Clifford gate constrains the code parameters~\cite{PY2015,JKY2018,KBK2022,Prakash2026}.
Trade-offs between transversal gates and the code parameters are also known for continuous symmetries~\cite{FNASPHP2020,KD2021}, and they bound the precision of a transversal gate of a code with $d\ge2$~\cite{LZ2023,LZ2021}.

Beyond stabilizer codes, nonadditive and permutation-invariant codes~\cite{PR2004,Gross2021} realize further groups of transversal gates~\cite{KT2024,HLZ2026}, such as the binary icosahedral group~\cite{ZWHZ2025,KT2023,KT2024twisted}.
The XP formalism determines the transversal diagonal logical gates with a given precision for a class of codes that includes nonadditive codes~\cite{WBB2022}.

He \textit{et al.}~\cite{HZHZ2026} described the transversal diagonal gates of a qubit code by an integer matrix built from the code projector.
They showed that the logical actions form a finite group when every single-qubit $Z$ error is detectable.

However, three questions remain open for general quantum codes.
First, what is the group of logical actions of the transversal diagonal gates?
Second, what is a necessary and sufficient condition for the finiteness of the transversal logical gates?
Third, how does the distance quantitatively constrain a transversal gate?

In this work, we study the transversal gates $U_1\otimes\cdots\otimes U_n$ of an arbitrary subspace code on $n$ qudits of finite dimension, where each $U_j$ is a single-qudit unitary.
Every such gate is diagonal in some product basis, and we therefore start from the transversal diagonal gates, which are the transversal gates that are diagonal in a fixed product basis.

The first result is a structure theorem, which identifies the group of logical actions of the transversal diagonal gates with the Pontryagin dual of a quotient of two integer lattices determined by the code projector.
The second result is a criterion for the finiteness of this group in terms of the error detection capability of the code.
Applied to every product basis, it gives a necessary and sufficient version of the Eastin--Knill theorem.
The third result is a lower bound on the total rotation angle of a transversal diagonal gate in terms of its logical phase difference and the distance.
We also show that this bound is tight.
The proofs are given in the Supplemental Material~\cite{SupplementalMaterial}.

\paragraph{Setup.}---%
We consider $n\ge1$ qudits, where the $j$-th qudit has a Hilbert space with an orthonormal basis $\ket{v_j}$ labeled by the elements $v_j$ of a finite set $V$ with $|V|\ge2$.
This setup includes qudits of different dimensions, since we can embed each qudit into the direct sum of the Hilbert spaces of all qudits, whose basis we label by $V$.
The physical Hilbert space is the $n$-fold tensor product $\Hphys\coloneqq(\C^{|V|})^{\otimes n}$, and its product basis is $\ket{x}\coloneqq\ket{x_1}\otimes\cdots\otimes\ket{x_n}$ with $x=(x_1,\dots,x_n)\in V^n$.
The code space is a subspace $\Hc\subset\Hphys$ of dimension at least two.
We write $P$ for the orthogonal projector onto $\Hc$ and $P_{x,y}\coloneqq\mel{x}{P}{y}$ for its matrix elements.

We write $\TT\coloneqq\R/\Z$ for the group of angles in units of $2\pi$, so that an angle $t\in\TT$ corresponds to the phase $e^{2\pi it}\in\UU$.
A transversal gate that is diagonal in this product basis is specified by angles $\theta=(\theta_{j,v_j})\in\TT^{n\times|V|}$ with $j\in\{1,\dots,n\}$ and $v_j\in V$, and it is given by
\begin{equation}
  U_\theta\coloneqq\bigotimes_{j=1}^n\sum_{v_j\in V}e^{2\pi i\theta_{j,v_j}}\ketbra{v_j}{v_j}
  =\sum_{x\in V^n}e^{2\pi i\,\theta\cdot q_x}\ketbra{x}{x} .
  \label{eq:Utheta}
\end{equation}
Here, $q_x\in\Z^{n\times|V|}$ is the integer vector with components $(q_x)_{j,v_j}\coloneqq\delta_{x_j,v_j}$, which we call the ``charge'' of $\ket{x}$.
For $\theta\in\TT^{n\times|V|}$ and $q\in\Z^{n\times|V|}$, we write $\theta\cdot q\coloneqq\sum_{j,v_j}\theta_{j,v_j}q_{j,v_j}\in\TT$, so that $\theta\cdot q_x=\sum_j\theta_{j,x_j}$.
We call $U_\theta$ a transversal diagonal gate.
Unless another basis is specified, we call an operator diagonal when it is diagonal in the product basis $\ket{x}$.

A unitary $U$ is a logical gate exactly when it preserves the code space, $U\Hc=\Hc$, which is equivalent to $UP=PU$.
The transversal logical diagonal gates form a group $\Lg$.
We call a logical gate ``logically trivial'' when it acts as a scalar on the code space, and the logically trivial gates in $\Lg$ form its subgroup $\Trv$,
\begin{align}
  \Lg&\coloneqq\{U_\theta\mid U_\theta P=PU_\theta\},\\
  \Trv&\coloneqq\{U_\theta\mid U_\theta P=cP\ \text{for some}\ c\in\UU\}.
\end{align}
Two elements of $\Lg$ have the same logical action up to a global phase exactly when they differ by an element of $\Trv$, and the quotient $\Lg/\Trv$ is the group of logical actions of transversal diagonal gates.

\paragraph{Structure of the logical actions.}---%
We determine the group of logical actions $\Lg/\Trv$ using two pieces of data of the code space.
The first is its support $\supp\Hc\coloneqq\{x\in V^n\mid P_{x,x}\neq0\}$, which is the set of basis states that appear in some code state.
The second is the set of pairs $(x,y)$ with $P_{x,y}\neq0$, which we call ``connected.''
For a diagonal unitary $U=\sum_{x\in V^n}f(x)\ketbra{x}{x}$, the matrix elements of $UP-PU$ are $(f(x)-f(y))P_{x,y}$.
Hence $U$ is a logical gate if and only if $f(x)=f(y)$ whenever $P_{x,y}\neq0$, and it is logically trivial if and only if $f$ is constant on $\supp\Hc$.

These conditions lead us to define two subgroups of $\Z^{n\times|V|}$ generated by the differences $q_x-q_y$,
\begin{align}
  \MD&\coloneqq\langle q_x-q_y\mid x,y\in\supp\Hc\rangle_{\Z},\label{eq:Qsupp}\\
  \MG&\coloneqq\langle q_x-q_y\mid x,y\in\supp\Hc,\ P_{x,y}\neq0\rangle_{\Z},\label{eq:Qconn}
\end{align}
which satisfy $\MG\subset\MD$.

For a subgroup $K\subset\Z^{n\times|V|}$, we write $K^\perp\coloneqq\{\theta\in\TT^{n\times|V|}\mid\theta\cdot q=0\ \text{for all}\ q\in K\}$.
Applying the conditions above to $f(x)=e^{2\pi i\,\theta\cdot q_x}$, we find that $U_\theta$ belongs to $\Lg$ exactly when $\theta\in\MG^\perp$, and to $\Trv$ exactly when $\theta\in\MD^\perp$, so that $\Lg/\Trv\cong\MG^\perp/\MD^\perp$.

We define the quotient group
\begin{equation}
  \MQ\coloneqq\MD/\MG,
\end{equation}
which we call the ``charge group.''
This group is a finitely generated abelian group, generated by the classes of the vectors $q_x-q_y$ with $x,y\in\supp\Hc$.
Every finitely generated abelian group is a direct sum of copies of $\Z$ and of cyclic groups $\Z_m\coloneqq\Z/m\Z$~\cite{DF2004}, so that
\begin{equation}
  \MQ\cong\Z^{r}\oplus\bigoplus_i\Z_{m_i}
  \label{eq:decomp}
\end{equation}
for an integer $r\ge0$, called the rank, and finitely many integers $m_i\ge2$.
We call $\Z^{r}$ the free part and $\bigoplus_i\Z_{m_i}$ the torsion part.
This yields the following structure theorem.

\begin{thm}[Structure theorem]
\label{thm:class}
For every code,
\begin{equation}
  \Lg/\Trv\cong\Hom(\MQ,\UU)\cong\UU^{r}\times\prod_i\Z_{m_i}.
\end{equation}
In particular, $\Lg/\Trv$ is a finite group if and only if $r=0$.
\end{thm}

Here, $\Hom(G,\UU)$ is the group of homomorphisms from an abelian group $G$ to $\UU$, which is the Pontryagin dual of $G$~\cite{Rudin1962}.
These homomorphisms are called the characters of $G$.
The first isomorphism sends a gate $U_\theta\in\Lg$ to the character of $\MQ$ given by $q\mapsto e^{2\pi i\,\theta\cdot q}$ for $q\in\MD$, which is the phase that $U_\theta$ assigns to each charge difference.
Every character of $\MQ$ arises from a gate in this way, because every character of the subgroup $\MD$ extends to $\Z^{n\times|V|}$.
The second follows from $\Hom(\Z,\UU)\cong\UU$ and $\Hom(\Z_m,\UU)\cong\Z_m$.

The free part gives $r$ continuous rotations, and the torsion part gives discrete gates of orders $m_i$.
We can compute the decomposition in Eq.~\eqref{eq:decomp} from Smith normal forms of integer matrices whose columns generate $\MD$ and $\MG$ in Eqs.~\eqref{eq:Qsupp} and \eqref{eq:Qconn}.

Physically, the charge group $\MQ$ is generated by the charge differences between the basis states in $\supp\Hc$, where the charges of a connected pair are identified, and a logical action assigns a phase to each difference.
The free part corresponds to integer-valued charges, like a particle number, and the torsion part corresponds to $\Z_{m_i}$-valued charges, like a parity.

In rotor and bosonic codes of CSS type, the torsion part of a homology group with integer coefficients likewise gives logical qudits~\cite{VCT2024,XWVA2025}.
For Tiger codes, a polynomial phase gate $e^{2\pi ip(\hat n)}$ preserves the code space if and only if $p$ is constant modulo one on the Fock states in each code basis state~\cite{PLV2026}, which parallels the condition $\theta\in\MG^\perp$.

Qubit codes can have orders $m_i$ other than powers of two.
An example with $m_1=3$ is the four-qubit code of distance two spanned by
\begin{align}
  \ket{\bar0}&\coloneqq\frac{1}{\sqrt{3}}\,\ket{0000}+\frac{1}{\sqrt{6}}\sum_{|x|=3}\ket{x},\nonumber\\
  \ket{\bar1}&\coloneqq\frac{1}{\sqrt{3}}\,\ket{1111}-\frac{1}{\sqrt{6}}\sum_{|x|=1}\ket{x},
  \label{eq:fourqubit}
\end{align}
where $|x|$ is the Hamming weight of $x$.
This code has $\MQ\cong\Z_3$, and $\diag(1,e^{2\pi i/3})^{\otimes4}$ acts as the logical gate $\diag(1,e^{2\pi i/3})$.

\paragraph{Finiteness and error detection.}---%
We next characterize the finiteness of $\Lg/\Trv$ by the error detection capability of the code.
We say that an operator $E$ is detectable exactly when the Knill--Laflamme condition~\cite{KL1997}
\begin{equation}
  PEP=cP
  \label{eq:KL}
\end{equation}
holds for some $c\in\C$.
The distance $d$ of the code is the smallest number of qudits that support an undetectable operator.
The diagonal distance $\dd$ ($\ge d$) is the same quantity for operators diagonal in the product basis.

For real angles $\theta\in\R^{n\times|V|}$, the gate in Eq.~\eqref{eq:Utheta} is $U_\theta=e^{2\pi iH_\theta}$ with the generator
\begin{equation}
  H_\theta\coloneqq\sum_{j=1}^n\sum_{v_j\in V}\theta_{j,v_j}\,\ketbra{v_j}{v_j}_j
  =\sum_{x\in V^n}(\theta\cdot q_x)\,\ketbra{x}{x},
  \label{eq:hthetamain}
\end{equation}
where $\ketbra{v_j}{v_j}_j$ acts on the $j$-th qudit, so that $H_\theta$ is a sum of single-qudit real diagonal operators.

By Theorem~\ref{thm:class}, $\Lg/\Trv$ is finite exactly when $r=0$.
The rank $r$ counts the number of independent one-parameter families of logical actions in the continuous part $\UU^{r}$.
Such a family is given by the gates $U_{t\theta}=e^{2\pi itH_\theta}$ with $t\in\R$.
These gates are logical for all $t$ exactly when $H_\theta$ commutes with $P$, and their logical actions are trivial for all $t$ exactly when $H_\theta$ acts as a scalar on the code space.
The rank $r$ is therefore the number of independent generators that commute with $P$, modulo those that act as scalars on the code space.
The derivation of Theorem~\ref{thm:class}, repeated for the generators $H_\theta$ in place of the gates $U_\theta$, shows that these generators form the real vector space $\Hom(\MQ,\R)$, whose dimension is $r$ because $\Hom(\Z,\R)\cong\R$ and $\Hom(\Z_m,\R)=0$.

A generator that commutes with $P$ satisfies $PH_\theta P=H_\theta P$, so that the Knill--Laflamme condition in Eq.~\eqref{eq:KL} becomes $H_\theta P=cP$.
Such a generator is thus detectable if and only if it acts as a scalar on the code space.
Therefore, $r$ is the number of generators that commute with $P$ and are independent modulo the detectable ones.
Recall that $H_\theta$ is a sum of single-qudit diagonal operators, which relates $r$ to the diagonal distance.
Every single-qudit diagonal operator, and hence every $H_\theta$, is detectable if and only if $\dd\ge2$.
This yields the following theorem.

\begin{thm}[Diagonal Eastin--Knill theorem]
\label{thm:ek}
For every code, $\Lg/\Trv$ is a finite group if and only if every generator $H_\theta$ that commutes with $P$ is detectable.
In particular, $\Lg/\Trv$ is finite whenever $\dd\ge2$.
\end{thm}

For qubit codes, it was shown in Ref.~\cite{HZHZ2026} that $\Lg/\Trv$ is finite whenever $\dd\ge2$.
Theorem~\ref{thm:ek} extends this result to general quantum codes and gives a necessary and sufficient condition.
The condition $\dd\ge2$ is sufficient but not necessary.
For example, for the two-qubit code spanned by $(\ket{00}+\ket{01}+\ket{10})/\sqrt3$ and $\ket{11}$, the operator $Z_1$ is undetectable, while every generator that commutes with $P$ acts as a scalar on the code space, so that $\Lg/\Trv$ is trivial.

\paragraph{Relation to the Eastin--Knill theorem.}---%
We next extend Theorem~\ref{thm:ek} to all transversal gates and compare it with the Eastin--Knill theorem~\cite{EK2009}.
The results above are stated for the fixed product basis.
However, we only used that the basis is a tensor product of orthonormal bases of the qudits.
The results therefore hold for a general product basis, which consists of the states $R\ket{x}$ with $R\coloneqq R_1\otimes\cdots\otimes R_n$ for single-qudit unitaries $R_j$.
In this basis, the transversal diagonal gates are $RU_\theta R^\dagger$, and their generators are $RH_\theta R^\dagger$.

Let $\Lall$ be the group of transversal logical gates $U_1\otimes\cdots\otimes U_n$, and let $\Iall$ be its subgroup of logically trivial gates, so that $\Lall/\Iall$ is the group of logical actions of transversal gates.
Every transversal gate is diagonal in some product basis, and the generators $RH_\theta R^\dagger$ of all product bases together are the sums $H=\sum_jh_j$ of single-qudit Hermitian operators $h_j$.
This leads to the following corollary.

\begin{cor}[Eastin--Knill theorem in necessary and sufficient form]
\label{cor:ek}
The group $\Lall/\Iall$ is finite if and only if every sum $H=\sum_jh_j$ of single-qudit Hermitian operators that commutes with $P$ is detectable.
\end{cor}

The necessity can be shown straightforwardly.
If a sum $H$ that commutes with $P$ is undetectable, it has two distinct eigenvalues on the code space, and the logical actions of the transversal gates $e^{2\pi itH}$ with $t\in\R$ form a continuous one-parameter group.
The sufficiency follows the Lie-group argument of Eastin and Knill~\cite{EK2009}, which uses the detectability only of the sums $H$ that commute with $P$.

The Eastin--Knill theorem states that $\Lall/\Iall$ is finite for every code with distance $d\ge2$~\cite{EK2009}.
Corollary~\ref{cor:ek} contains this statement, because for a code with $d\ge2$ every single-qudit operator, and hence every sum $H$, is detectable.
The condition of Corollary~\ref{cor:ek} is weaker than $d\ge2$, and it is also necessary.

A necessary and sufficient condition for universal transversal gates under a general error model~\cite{GMS2024} and a representation-theoretic form of the Eastin--Knill theorem~\cite{KT2025} are also known.
Each of them excludes a continuous group of logical actions under a detectability condition.

\paragraph{Lower bound on the total rotation angle.}---%
We next bound how much a transversal diagonal gate must rotate the qudits to have a nontrivial logical action.
To state the bound, we write $\|t\|\coloneqq\min_{k\in\Z}|t-k|$ for the distance from $t\in\TT$ to the nearest integer.

\begin{figure}[t]
\centering
\begin{tikzpicture}[scale=0.85]
  \def\r{1.5}
  \draw[gray] (0,0) circle (\r);
  \draw[gray] (0:\r-0.12) -- (0:\r+0.12);
  \node[gray,right] at (0:\r+0.12) {$0$};
  \draw[line width=2.2pt,red!75!black] (305:\r) arc (305:430:\r);
  \foreach \ang in {305,335,30,70} {
    \fill (\ang:\r) circle (2.2pt);
  }
  \node[below right] at (305:\r+0.02) {$\theta_{j,0}$};
  \node[right] at (335:\r+0.1) {$\theta_{j,1}$};
  \node[right] at (30:\r+0.1) {$\theta_{j,2}$};
  \node[above right] at (70:\r+0.02) {$\theta_{j,3}$};
  \draw[red!75!black,<->] (305:\r-0.3) arc (305:430:\r-0.3);
  \node[red!75!black] at (8:\r-0.62) {$w_j$};
\end{tikzpicture}
\caption{Width $w_j$ of the $j$-th qudit for $|V|=4$.
The angles $\theta_{j,v_j}$ are points on the circle $\TT$ of unit circumference, and $w_j$ is the length of the shortest arc (thick line) that contains them.}
\label{fig:width}
\end{figure}
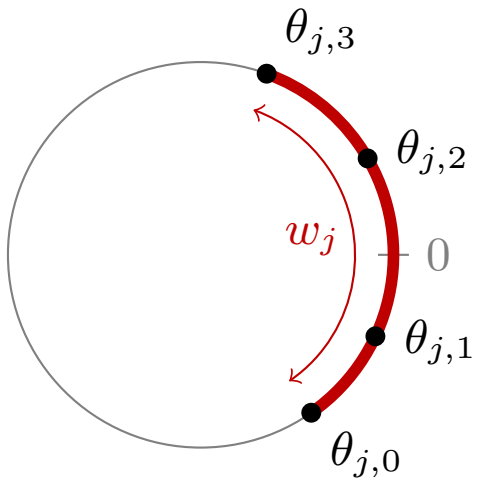

For a gate $U_\theta$, we define the width $w_j$ of the $j$-th qudit as the length of the shortest arc of the circle $\TT$ that contains all the angles $\theta_{j,v_j}$ with $v_j\in V$ (Fig.~\ref{fig:width}).
Adding a constant to the angles of the $j$-th qudit only multiplies $U_\theta$ by a global phase and does not change the width.
We can therefore take the angles as real numbers with $0\le\theta_{j,v_j}\le w_j$.
We define the total rotation angle as
\begin{equation}
  W(\theta)\coloneqq\sum_{j=1}^nw_j .
\end{equation}

Let $U_\theta\in\Lg$ have a nontrivial logical action, so that it has two distinct eigenvalues $e^{2\pi i\alpha_1}$ and $e^{2\pi i\alpha_2}$ on the code space.
We define a logical phase difference of $U_\theta$ as $\delta\coloneqq\alpha_2-\alpha_1\in\TT$, which is nonzero.
The total rotation angle is then bounded below as follows.

\begin{thm}[Lower bound on the total rotation angle]
\label{thm:rot}
Let $U_\theta\in \Lg$ have a logical phase difference $\delta$.
Then
\begin{equation}
  W(\theta)\ge
  \begin{cases}
    \dfrac{\dd}{2} & \text{if $\dd$ is even},\\[2ex]
    \dfrac{\dd-1}{2}+\|\delta\| & \text{if $\dd$ is odd}.
  \end{cases}
  \label{eq:bound}
\end{equation}
\end{thm}

The proof consists of two steps.
With the angles taken as $0\le\theta_{j,v_j}\le w_j$, the eigenvalues of $H_\theta$ in Eq.~\eqref{eq:hthetamain} satisfy $0\le\theta\cdot q_x\le W(\theta)$.
Let $\ket*{\bar\psi_1}$ and $\ket*{\bar\psi_2}$ be eigenvectors of $U_\theta$ in the code space with eigenvalues $e^{2\pi i\alpha_1}$ and $e^{2\pi i\alpha_2}$.
We define
\begin{equation}
  \Theta_l\coloneqq\{\theta\cdot q_x\mid\braket{x}{\bar\psi_l}\ne0\},\qquad l=1,2.
\end{equation}

In the first step, we can construct a diagonal operator $p(H_\theta)$ whose expectation values in $\ket*{\bar\psi_1}$ and $\ket*{\bar\psi_2}$ differ.
Here, $p$ is the Lagrange interpolating polynomial that vanishes on $\Theta_1$ and equals unity on $\Theta_2$.
This operator $p(H_\theta)$ is a sum of products of at most $|\Theta_1|+|\Theta_2|-1$ single-qudit diagonal operators, where $|\Theta_l|$ is the number of elements of $\Theta_l$.
Since it is undetectable, we obtain $|\Theta_1|+|\Theta_2|\ge\dd+1$.
This step uses the same moment conditions that Ref.~\cite{HZHZ2026} uses as necessary conditions in a code search.

In the second step, we order the points of $\Theta_1\cup\Theta_2$ as $t_0<t_1<\cdots$.
Every $t\in\Theta_l$ satisfies $e^{2\pi it}=e^{2\pi i\alpha_l}$.
Two distinct points $t$ and $t'$ therefore satisfy
\begin{equation}
  |t-t'|\ge
  \begin{cases}
    1 & \text{if $t,t'\in\Theta_l$},\\
    \|\delta\| & \text{if $t\in\Theta_1$ and $t'\in\Theta_2$}.
  \end{cases}
\end{equation}
Among three consecutive points, two belong to the same set, so that $t_{i+2}-t_i\ge1$.
Since $0\le t_0$ and $t_{\dd}\le W(\theta)$, grouping the $\dd$ differences $t_{i+1}-t_i$ in pairs gives Eq.~\eqref{eq:bound}, where for odd $\dd$ the remaining difference is at least $\|\delta\|$.

Since the right-hand side is nondecreasing in $\dd$ and $\dd\ge d$, the bound also holds with the distance $d$ in place of $\dd$.
In this form, it applies to every transversal logical gate $U_1\otimes\cdots\otimes U_n$, where the angles $\theta_{j,v_j}$ are given by the eigenvalues $e^{2\pi i\theta_{j,v_j}}$ of $U_j$.

Theorem~\ref{thm:rot} has three direct consequences.
First, the diagonal distance is bounded by the total rotation angle as $\dd\le2W(\theta)+1-2\|\delta\|$, so that a nontrivial logical action with a small total rotation angle requires a small diagonal distance.
Second, if $\dd\ge2$ and $W(\theta)<1$, then $U_\theta$ is logically trivial.

Third, fixing the angles turns Eq.~\eqref{eq:bound} into a lower bound on the number of qudits.
For qubits, if $U_\theta$ rotates every qubit by $\pm1/N$ with an integer $N\ge2$, then $W(\theta)=n/N$ and
\begin{equation}
  n\ge
  \begin{cases}
    \dfrac{N\dd}{2} & \text{if $\dd$ is even},\\[2ex]
    \dfrac{N(\dd-1)}{2}+N\|\delta\| & \text{if $\dd$ is odd}.
  \end{cases}
  \label{eq:sites}
\end{equation}
For example, a code on which $T^{\otimes n}$ acts as a logical $T$ gate has $N=8$ and $\|\delta\|=1/8$, and it satisfies $n\ge4\dd-3$ for odd $\dd$ and $n\ge4\dd$ for even $\dd$.
Thus $\dd\le(n+3)/4$, and the diagonal distance, which is the distance against $Z$-type errors for qubits, is at most about a quarter of the number of qubits.

For comparison, the transversal Singleton bound of Ref.~\cite{Prakash2026} gives $n\ge3d_Z-2$ for a CSS code with one logical qubit and a transversal $T$ gate, where $d_Z$ is the distance against $Z$-type errors.
This corresponds to a relative distance $d_Z/n$ of at most about $1/3$.
For the gate $T^{\otimes n}$, our bound gives $\dd/n$ of at most about $1/4$ for every qubit code, including non-CSS and nonadditive codes.

\paragraph{Tightness of the bound.}---%
The four-qubit code in Eq.~\eqref{eq:fourqubit} satisfies our bound with equality.
This code has $d=2$ and $\dd=3$, and its gate has $W=4/3$, which equals the right-hand side of Eq.~\eqref{eq:bound} for $\dd=3$ and $\|\delta\|=1/3$.
The bound with $d$ in place of $\dd$ gives the weaker bound $W\ge1$.

More generally, we can construct permutation-invariant codes of every distance $d\ge2$ that satisfy our bound with equality.
For integers $N$ and $M$ with $d\le M\le N-d$, the gate $\diag(1,e^{2\pi i/N})^{\otimes n}$ acts on such a code as the logical gate $\diag(1,e^{2\pi iM/N})$.
The code has the diagonal distance $\dd=d$ and $n=dN/2$ qubits for even $d$ and $n=(d-1)N/2+M$ qubits for odd $d$.
Equation~\eqref{eq:sites} holds with equality when $d$ is even or $M\le N/2$.
For odd $d$ and even $N$, they agree with the codes of Ref.~\cite{OJB2024}.
For $d=3$, these codes include those of Ref.~\cite{KT2024} and are among those of Ref.~\cite{AAB2024}.
We extend them to even $d$ and to odd $N$ following the construction of Refs.~\cite{MO2020,Ouyang2014}.

Our bound is also tight for the $T$ gate.
For $N=8$ and $M=1$, we can construct codes with diagonal distance $\dd$ on $n=4\dd-3$ qubits for every odd $\dd$, for which $\dd\le(n+3)/4$ holds with equality, although their code distance is unity.

For the distance $d$, a code on which $T^{\otimes n}$ acts as a logical $T$ gate requires $n\ge9$ for $d=2$ and $n\ge11$ for $d=3$.
We can construct codes that satisfy both bounds with equality.
The code on 11 qubits has the same length as the known permutation-invariant code~\cite{KT2024,AAB2024}, on which $T^{\otimes11}$ acts as the logical $T^3$ gate.
These values hold for the same gate $T$ on every qubit.
If the powers of $T$ may differ between the qubits, a seven-qubit code with $d=3$ is known~\cite{ZWHZ2025}.

\paragraph{Example.}---%
The structure theorem also gives the angles for a prescribed logical action.
For the 15-qubit Reed--Muller code~\cite{BK2005}, the Smith normal form gives $\MQ\cong\Z_8$, and it returns the uniform angles $\theta_{j,1}-\theta_{j,0}=1/8$ for a generator of the group of logical actions.
This is the known action of $T^{\otimes15}$ as the logical $T^\dagger$ gate, and its total rotation angle $W=15/8$ satisfies our bound $W\ge9/8$ for $\dd=3$.

\paragraph{Summary and outlook.}---%
In this work, we have determined the group of logical actions of the transversal diagonal gates of an arbitrary quantum code on a finite-dimensional Hilbert space and related it to the error detection capability in the same basis.
This group is the Pontryagin dual of the charge group $\MQ$.
It is finite if and only if every sum of single-qudit diagonal Hermitian operators that commutes with $P$ is detectable.
Each of its nontrivial elements requires a total rotation angle that is bounded below in terms of the diagonal distance.
Our results suggest that the limitations on transversal gates are governed for each basis by the undetectable errors of the code.
It would be interesting to compute the charge group $\MQ$ for known families of codes and to clarify which structure of a quantum code it reflects.
Extensions to circuits with multi-qudit diagonal gates and to infinite-dimensional local Hilbert spaces will be reported in forthcoming papers.

\paragraph{Acknowledgments.}---%
K.E. is supported by JST SPRING Grant No. JPMJSP2108 and JST NEXUS Grant No. JPMJNX26C2.
J.H. is supported by MEXT Quantum Leap Flagship Program (MEXT Q-LEAP) Grant No. JPMXS0120319794, JST COI-NEXT Grant No. JPMJPF2014, and JST CREST Grant No. JPMJCR24I3.

\paragraph{Use of AI tools.}---%
Anthropic models (Claude Opus 5.5 and Claude Fable 5.2) and OpenAI models (GPT-6 Astra and GPT-6.2 Astra) were used in this work.
They assisted with deriving the proofs, formalizing them in Lean, checking calculations, searching the literature, and drafting and editing the manuscript.
The authors directed this work, verified all proofs and results themselves, and take responsibility for the final manuscript.

\bibliography{main}

@article{EK2009,
  author  = {Eastin, B. and Knill, E.},
  title   = {Restrictions on transversal encoded quantum gate sets},
  journal = {Phys. Rev. Lett.},
  volume  = {102},
  pages   = {110502},
  year    = {2009},
  doi     = {10.1103/PhysRevLett.102.110502}
}

@inproceedings{Shor1996,
  author    = {Shor, P. W.},
  title     = {Fault-tolerant quantum computation},
  booktitle = {Proceedings of the 37th Conference on Foundations of Computer Science},
  publisher = {IEEE},
  pages     = {56--65},
  year      = {1996},
  doi     = {10.1109/SFCS.1996.548464}
}

@article{Gottesman1998,
  author  = {Gottesman, D.},
  title   = {Theory of fault-tolerant quantum computation},
  journal = {Phys. Rev. A},
  volume  = {57},
  pages   = {127},
  year    = {1998},
  doi     = {10.1103/PhysRevA.57.127}
}

@article{Haruna2026,
  author  = {Haruna, J.},
  title   = {Homological origin of the transversal implementability of logical diagonal gates in quantum {CSS} codes},
  journal = {Prog. Theor. Exp. Phys.},
  volume  = {2026},
  pages   = {083A03},
  year    = {2026},
  doi     = {10.1093/ptep/ptag133}
}

@misc{EH2026,
  author        = {Ehara, K. and Haruna, J.},
  title         = {Homological classification of logical diagonal gates in the {C}lifford hierarchy},
  year          = {2026},
  eprint        = {2611.39364},
  archivePrefix = {arXiv}
}

@article{WQB2023,
  author  = {Webster, M. A. and Quintavalle, A. O. and Bartlett, S. D.},
  title   = {Transversal diagonal logical operators for stabiliser codes},
  journal = {New J. Phys.},
  volume  = {25},
  pages   = {103018},
  year    = {2023},
  doi     = {10.1088/1367-2630/acfc5f}
}

@misc{CLMRS2026,
  author        = {Camps-Moreno, E. and L{\'o}pez, H. H. and Matthews, G. L. and Rengaswamy, N. and San-Jos{\'e}, R.},
  title         = {Transversal gates for quantum {CSS} codes},
  year          = {2026},
  eprint        = {2601.21514},
  archivePrefix = {arXiv}
}

@article{HLC2022,
  author  = {Hu, J. and Liang, Q. and Calderbank, R.},
  title   = {Designing the quantum channels induced by diagonal gates},
  journal = {Quantum},
  volume  = {6},
  pages   = {802},
  year    = {2022},
  doi     = {10.22331/q-2022-09-08-802}
}

@article{AJ2016,
  author  = {Anderson, J. T. and Jochym-O'Connor, T.},
  title   = {Classification of transversal gates in qubit stabilizer codes},
  journal = {Quantum Inf. Comput.},
  volume  = {16},
  pages   = {771},
  year    = {2016},
  doi     = {10.26421/QIC16.9-10-3}
}

@article{RCNP2020,
  author  = {Rengaswamy, N. and Calderbank, R. and Newman, M. and Pfister, H. D.},
  title   = {On optimality of {CSS} codes for transversal {$T$}},
  journal = {IEEE J. Sel. Areas Inf. Theory},
  volume  = {1},
  pages   = {499},
  year    = {2020},
  doi     = {10.1109/JSAIT.2020.3012914}
}

@article{WBB2022,
  author  = {Webster, M. A. and Brown, B. J. and Bartlett, S. D.},
  title   = {The {XP} stabiliser formalism: a generalisation of the {P}auli stabiliser formalism with arbitrary phases},
  journal = {Quantum},
  volume  = {6},
  pages   = {815},
  year    = {2022},
  doi     = {10.22331/q-2022-09-22-815}
}

@misc{ZWHZ2025,
  author        = {Zhang, C. and Wu, Z. and Huang, S. and Zeng, B.},
  title         = {Transversal gates in nonadditive quantum codes},
  year          = {2025},
  eprint        = {2504.20847},
  archivePrefix = {arXiv}
}

@article{KT2023,
  author  = {Kubischta, E. and Teixeira, I.},
  title   = {Family of quantum codes with exotic transversal gates},
  journal = {Phys. Rev. Lett.},
  volume  = {131},
  pages   = {240601},
  year    = {2023},
  doi     = {10.1103/PhysRevLett.131.240601}
}

@article{KT2024,
  author  = {Kubischta, E. and Teixeira, I.},
  title   = {Permutation-invariant quantum codes with transversal generalized phase gates},
  journal = {IEEE Trans. Inf. Theory},
  volume  = {71},
  pages   = {485},
  year    = {2025},
  doi     = {10.1109/TIT.2024.3487964}
}

@article{Gross2021,
  author  = {Gross, J. A.},
  title   = {Designing codes around interactions: the case of a spin},
  journal = {Phys. Rev. Lett.},
  volume  = {127},
  pages   = {010504},
  year    = {2021},
  doi     = {10.1103/PhysRevLett.127.010504}
}

@article{PR2004,
  author  = {Pollatsek, H. and Ruskai, M. B.},
  title   = {Permutationally invariant codes for quantum error correction},
  journal = {Linear Algebra Appl.},
  volume  = {392},
  pages   = {255},
  year    = {2004},
  doi     = {10.1016/j.laa.2004.06.014}
}

@article{KT2024twisted,
  author  = {Kubischta, E. and Teixeira, I.},
  title   = {Quantum codes from twisted unitary $t$-groups},
  journal = {Phys. Rev. Lett.},
  volume  = {133},
  pages   = {030602},
  year    = {2024},
  doi     = {10.1103/PhysRevLett.133.030602}
}

@article{HLZ2026,
  author  = {He, X. and Lu, S. and Zeng, B.},
  title   = {Lean-verified discovery of exact nonadditive quantum codes with artificial intelligence assistants},
  journal = {PRX Intelligence},
  volume  = {1},
  pages   = {023018},
  year    = {2026},
  doi     = {10.1103/vn2w-p188}
}

@misc{HZHZ2026,
  author        = {He, X. and Zhang, C. and Huang, S. and Zeng, B.},
  title         = {Finite classification of transversal diagonal gates beyond stabilizer codes},
  year          = {2026},
  eprint        = {2610.29955},
  archivePrefix = {arXiv}
}

@article{LZ2023,
  author  = {Liu, Z.-W. and Zhou, S.},
  title   = {Approximate symmetries and quantum error correction},
  journal = {npj Quantum Inf.},
  volume  = {9},
  pages   = {119},
  year    = {2023},
  doi     = {10.1038/s41534-023-00788-4}
}

@misc{LZ2021,
  author        = {Liu, Z.-W. and Zhou, S.},
  title         = {Quantum error correction meets continuous symmetries: fundamental trade-offs and case studies},
  year          = {2021},
  eprint        = {2111.06360},
  archivePrefix = {arXiv}
}

@article{FNASPHP2020,
  author  = {Faist, P. and Nezami, S. and Albert, V. V. and Salton, G. and Pastawski, F. and Hayden, P. and Preskill, J.},
  title   = {Continuous symmetries and approximate quantum error correction},
  journal = {Phys. Rev. X},
  volume  = {10},
  pages   = {041018},
  year    = {2020},
  doi     = {10.1103/PhysRevX.10.041018}
}

@article{KD2021,
  author  = {Kubica, A. and Demkowicz-Dobrza{\'n}ski, R.},
  title   = {Using quantum metrological bounds in quantum error correction: a simple proof of the approximate {E}astin--{K}nill theorem},
  journal = {Phys. Rev. Lett.},
  volume  = {126},
  pages   = {150503},
  year    = {2021},
  doi     = {10.1103/PhysRevLett.126.150503}
}

@article{PY2015,
  author  = {Pastawski, F. and Yoshida, B.},
  title   = {Fault-tolerant logical gates in quantum error-correcting codes},
  journal = {Phys. Rev. A},
  volume  = {91},
  pages   = {012305},
  year    = {2015},
  doi     = {10.1103/PhysRevA.91.012305}
}

@article{JKY2018,
  author  = {Jochym-O'Connor, T. and Kubica, A. and Yoder, T. J.},
  title   = {Disjointness of stabilizer codes and limitations on fault-tolerant logical gates},
  journal = {Phys. Rev. X},
  volume  = {8},
  pages   = {021047},
  year    = {2018},
  doi     = {10.1103/PhysRevX.8.021047}
}

@misc{KBK2022,
  author        = {Koutsioumpas, S. and Banfield, D. and Kay, A.},
  title         = {The smallest code with transversal {$T$}},
  year          = {2022},
  eprint        = {2210.14066},
  archivePrefix = {arXiv}
}

@misc{Prakash2026,
  author        = {Prakash, S.},
  title         = {A {S}ingleton bound for codes with transversal non-{C}lifford gates, and a {T}sfasman-{V}l\u{a}du\c{t}-{Z}ink construction for large alphabets},
  year          = {2026},
  eprint        = {2612.00424},
  archivePrefix = {arXiv}
}

@misc{GMS2024,
  author        = {Gupta, P. and Morello, A. and Sanders, B. C.},
  title         = {Universal transversal gates},
  year          = {2024},
  eprint        = {2410.07045},
  archivePrefix = {arXiv}
}

@misc{KT2025,
  author        = {Kubischta, E. and Teixeira, I.},
  title         = {Intrinsic quantum codes},
  year          = {2025},
  eprint        = {2511.14840},
  archivePrefix = {arXiv}
}

@book{DF2004,
  author    = {Dummit, D. S. and Foote, R. M.},
  title     = {Abstract Algebra},
  edition   = {3rd},
  publisher = {Wiley},
  year      = {2004}
}

@book{Rudin1962,
  author    = {Rudin, W.},
  title     = {Fourier Analysis on Groups},
  publisher = {Interscience},
  address   = {New York},
  year      = {1962}
}

@article{VCT2024,
  author  = {Vuillot, C. and Ciani, A. and Terhal, B. M.},
  title   = {Homological quantum rotor codes: logical qubits from torsion},
  journal = {Commun. Math. Phys.},
  volume  = {405},
  pages   = {53},
  year    = {2024},
  doi     = {10.1007/s00220-023-04905-4}
}

@article{XWVA2025,
  author  = {Xu, Y. and Wang, Y. and Vuillot, C. and Albert, V. V.},
  title   = {Letting the tiger out of its cage: bosonic coding without concatenation},
  journal = {Phys. Rev. X},
  volume  = {15},
  pages   = {041025},
  year    = {2025},
  doi     = {10.1103/ls5r-vj7r}
}

@misc{PLV2026,
  author        = {Poirson, C. and Leverrier, A. and Vuillot, C.},
  title         = {Algebraic structure of {T}iger codes},
  year          = {2026},
  eprint        = {2607.22460},
  archivePrefix = {arXiv}
}

@article{KL1997,
  author  = {Knill, E. and Laflamme, R.},
  title   = {Theory of quantum error-correcting codes},
  journal = {Phys. Rev. A},
  volume  = {55},
  pages   = {900},
  year    = {1997},
  doi     = {10.1103/PhysRevA.55.900}
}

@article{Ouyang2014,
  author  = {Ouyang, Y.},
  title   = {Permutation-invariant quantum codes},
  journal = {Phys. Rev. A},
  volume  = {90},
  pages   = {062317},
  year    = {2014},
  doi     = {10.1103/PhysRevA.90.062317}
}

@article{AAB2024,
  author  = {Aydin, A. and Alekseyev, M. A. and Barg, A.},
  title   = {A family of permutationally invariant quantum codes},
  journal = {Quantum},
  volume  = {8},
  pages   = {1321},
  year    = {2024},
  doi     = {10.22331/q-2024-04-30-1321}
}

@article{OJB2024,
  author  = {Ouyang, Y. and Jing, Y. and Brennen, G. K.},
  title   = {Measurement-free code-switching protocol for low-overhead quantum computation using permutation-invariant codes},
  journal = {PRX Quantum},
  volume  = {6},
  pages   = {040341},
  year    = {2025},
  doi     = {10.1103/p28m-hb6x}
}

@article{MO2020,
  author  = {Movassagh, R. and Ouyang, Y.},
  title   = {Constructing quantum codes from any classical code and their embedding in ground space of local {H}amiltonians},
  journal = {Quantum},
  volume  = {8},
  pages   = {1541},
  year    = {2024},
  doi     = {10.22331/q-2024-11-27-1541}
}

@article{BK2005,
  author  = {Bravyi, S. and Kitaev, A.},
  title   = {Universal quantum computation with ideal {C}lifford gates and noisy ancillas},
  journal = {Phys. Rev. A},
  volume  = {71},
  pages   = {022316},
  year    = {2005},
  doi     = {10.1103/PhysRevA.71.022316}
}

@misc{SupplementalMaterial,
  note = {See Supplemental Material of ``\papertitle''}
}

\clearpage
\onecolumngrid
\begin{center}
{\Large\bfseries Supplemental Material of}\\[5pt]
{\large\bfseries \papertitle}
\end{center}
\begingroup
\makeatletter
\let\SMcontentsline\contentsline
\let\contentsline\@gobblefour
\addtocontents{toc}{\protect\let\protect\contentsline\protect\SMcontentsline}
\def\l@f@section{\addpenalty{\@secpenalty}}
\tableofcontents
\makeatother
\endgroup
\vspace{4ex}
\setcounter{secnumdepth}{2}
\setcounter{equation}{0}
\setcounter{figure}{0}
\renewcommand{\theequation}{S\arabic{equation}}
\renewcommand{\thefigure}{S\arabic{figure}}

\section{Preliminaries}

We use the setup and notation of the main text.

\subsection{Support and diagonal operators}

We first show that $\MG\subset\MD$, which the definition of the charge group $\MQ$ uses.
Since $P$ is an orthogonal projector, we have $P_{x,x}=\sum_{y\in V^n}|P_{x,y}|^2$, so that $P_{x,y}\ne0$ implies $x,y\in\supp\Hc$.
This gives $\MG\subset\MD$.

We next prove a lemma, which gives necessary and sufficient conditions for a diagonal operator to commute with $P$ and to act as a scalar on the code space.

\begin{slem}[Logicality condition]
\label{lem:block}
We consider a diagonal operator $D$ with the diagonal elements $f(x)\in\C$ for $x\in V^n$.
\begin{enumerate}
  \item[(a)] $DP=PD$ if and only if $f(x)=f(y)$ for every connected pair $(x,y)$.
  \item[(b)] $DP=cP$ with $c\in\C$ if and only if $f(x)=c$ for every $x\in\supp\Hc$.
\end{enumerate}
\end{slem}

\begin{proof}
(a) The matrix elements of $DP-PD$ are $(f(x)-f(y))P_{x,y}$, which proves the claim.

(b) The diagonal element of $(D-c)P$ at $x\in\supp\Hc$ is $(f(x)-c)P_{x,x}$, so that $f(x)=c$ on $\supp\Hc$ is necessary.
It is also sufficient, because the rows of $P$ outside $\supp\Hc$ vanish.
\end{proof}

\subsection{Characters and subgroups of $\Z^{L}$}

We review standard facts on the subgroups of $\Z^{L}$ and their characters, where $L\ge1$ is an integer, and we set $L=n|V|$ in the proofs of the main results.
We identify $\UU$ with $\TT$ through $e^{2\pi it}\leftrightarrow t$.

A character of an abelian group $K$ is a homomorphism from $K$ to $\UU$.
We define the set of characters of $K$ as
\begin{equation}
  \Hom(K,\UU)\coloneqq\{\chi\colon K\to\TT\mid\chi(a+b)=\chi(a)+\chi(b)\ \text{for all}\ a,b\in K\}.
\end{equation}
This set is an abelian group under pointwise addition $(\chi+\chi')(a)\coloneqq\chi(a)+\chi'(a)$.
This group is called the Pontryagin dual of $K$~\cite{Rudin1962}.

We first show that we can extend the domain $K'$ of every character $\chi'$ of a subgroup $K'\subset K$ to $K$.
This means that there is a character $\chi$ of $K$ with $\chi(a)=\chi'(a)$ for all $a\in K'$.
We then say that $\chi'$ can be extended to $K$, and we call $\chi$ an extension of $\chi'$.
We assume that $K$ is finitely generated, which means that there are elements $g_1,\dots,g_\ell\in K$ with
\begin{equation}
  K=\Bigl\{\sum_{i=1}^{\ell}c_ig_i\Bigm|c_1,\dots,c_\ell\in\Z\Bigr\}.
\end{equation}

\begin{slem}[Extension of characters]
\label{lem:ext}
Let $K$ be a finitely generated abelian group and $K'\subset K$ a subgroup.
Every character of $K'$ can be extended to $K$.
\end{slem}

\begin{proof}
Let $\chi'$ be a character of $K'$ and let $g\in K\setminus K'$.
The set $\{c\in\Z\mid cg\in K'\}$ is a subgroup of $\Z$ and equals $m\Z$ for some $m\ge0$.
If $m\ge1$ we choose $u\in\TT$ with
\begin{equation}
  mu=\chi'(mg),
\end{equation}
which is possible because every element of $\TT$ is divisible by $m$, and if $m=0$ we choose $u$ arbitrarily.

We set
\begin{equation}
  \chi(h+cg)\coloneqq\chi'(h)+cu
\end{equation}
for $h\in K'$ and $c\in\Z$.
If $h_1+c_1g=h_2+c_2g$, then $(c_1-c_2)g=h_2-h_1\in K'$, so that $c_1-c_2=mz$ for an integer $z$ and
\begin{equation}
  \chi'(h_2-h_1)=z\chi'(mg)=(c_1-c_2)u.
\end{equation}
Hence $\chi$ is a well-defined character of $K'+\Z g$ that extends $\chi'$.

Since $K$ is finitely generated, adding generators one at a time gives an extension to $K$.
\end{proof}

We next define the annihilator of a subgroup of $\Z^{L}$ and show that the quotient of two annihilators is a Pontryagin dual.
For $q\in\Z^{L}$ and $\theta$ in $\TT^{L}$ or $\R^{L}$, we write $\theta\cdot q\coloneqq\sum_{a=1}^{L}\theta_aq_a$.
For a subgroup $K\subset\Z^{L}$, we define the annihilator $K^\perp$ and the real orthogonal complement $K^\perp_{\R}$ as
\begin{equation}
  K^\perp\coloneqq\{\theta\in\TT^{L}\mid\theta\cdot q=0\ \text{for all}\ q\in K\},
  \qquad
  K^\perp_{\R}\coloneqq\{\theta\in\R^{L}\mid\theta\cdot q=0\ \text{for all}\ q\in K\}.
\end{equation}

\begin{slem}[Quotient of annihilators]
\label{lem:dual}
For subgroups $K'\subset K\subset\Z^{L}$, we have
\begin{equation}
  (K')^\perp/K^\perp\;\cong\;\Hom(K/K',\UU).
\end{equation}
\end{slem}

\begin{proof}
We define the map $\Phi\colon(K')^\perp\to\Hom(K/K',\UU)$, $\theta\mapsto\Phi_\theta$, by
\begin{equation}
  \Phi_\theta([q])\coloneqq\theta\cdot q,
  \label{eq:Phi}
\end{equation}
where $[q]$ is the class of $q\in K$ in $K/K'$.
The value $\theta\cdot q$ depends only on $[q]$, so that $\Phi$ is a well-defined homomorphism.
The kernel of $\Phi$ consists of all $\theta$ with $\theta\cdot q=0$ for all $q\in K$, which is $K^\perp$.

For the surjectivity, let $\xi\in\Hom(K/K',\UU)$.
The map $q\mapsto\xi([q])$ is a character of $K$ that vanishes on $K'$, and by Lemma~\ref{lem:ext} it extends to a character $\chi$ of $\Z^{L}$.
Let $\theta_a\in\TT$ be the value of $\chi$ on the $a$-th standard basis vector of $\Z^{L}$.
Then
\begin{equation}
  \chi(q)=\sum_{a=1}^{L}\theta_aq_a=\theta\cdot q
\end{equation}
for all $q\in\Z^{L}$, so that $\theta\in(K')^\perp$ and $\Phi_\theta=\xi$.
\end{proof}

We then determine the Pontryagin dual of a finitely generated abelian group.
A finitely generated abelian group $K$ is isomorphic to $\Z^{r}\oplus\bigoplus_{i}\Z_{m_i}$ with a unique integer $r=\rank K$ and integers $m_i\ge2$~\cite{DF2004}.
Every character $\chi$ of a direct sum $K_1\oplus K_2$ is written as $\chi(a_1,a_2)=\chi_1(a_1)+\chi_2(a_2)$ with characters $\chi_1$ of $K_1$ and $\chi_2$ of $K_2$, so that
\begin{equation}
  \Hom(K_1\oplus K_2,\UU)\cong\Hom(K_1,\UU)\times\Hom(K_2,\UU).
\end{equation}
A character of $\Z$ is determined by the image of $1$, and a character of $\Z_{m}$ by an element $u\in\TT$ with $mu=0$, so that $\Hom(\Z,\UU)\cong\UU$ and $\Hom(\Z_m,\UU)\cong\Z_m$.
Therefore
\begin{equation}
  \Hom(K,\UU)\cong\UU^{r}\times\prod_i\Z_{m_i},
  \label{eq:dualstructure}
\end{equation}
and $\Hom(K,\UU)$ is finite if and only if $\rank K=0$.

Finally, we show that the rank of the quotient $K/K'$ is the difference of the dimensions of the orthogonal complements $(K')^\perp_{\R}$ and $K^\perp_{\R}$.

\begin{slem}[Ranks]
\label{lem:rank}
For subgroups $K'\subset K\subset\Z^{L}$, we have
\begin{equation}
  \dim_{\R}(K')^\perp_{\R}-\dim_{\R}K^\perp_{\R}=\rank(K/K').
\end{equation}
\end{slem}

\begin{proof}
A subgroup of $\Z^{L}$ has a $\Z$-basis~\cite{DF2004}.
By the Smith normal form of integer matrices~\cite{DF2004}, we can choose a $\Z$-basis $b_1,\dots,b_k$ of $K$, an integer $k'\le k$, and positive integers $a_1,\dots,a_{k'}$ such that $a_1b_1,\dots,a_{k'}b_{k'}$ is a $\Z$-basis of $K'$.
The quotient is
\begin{equation}
  K/K'\cong\Z^{k-k'}\oplus\bigoplus_{i=1}^{k'}\Z_{a_i},
\end{equation}
whose rank is $k-k'$.

We show that $b_1,\dots,b_k$ are linearly independent over $\R$.
The equation
\begin{equation}
  \sum_{i=1}^{k}c_ib_i=0
\end{equation}
for $c\in\R^{k}$ is a system of linear equations with integer coefficients, and Gaussian elimination gives a basis of its solution space that consists of rational vectors.
A rational solution multiplied by a common denominator of its components is an integer solution, which vanishes because $b_1,\dots,b_k$ is a $\Z$-basis.
The only solution is therefore $c=0$.
Hence $\dim_{\R}\spn_{\R}K=k$, and likewise $\dim_{\R}\spn_{\R}K'=k'$.
The space $K^\perp_{\R}$ is the orthogonal complement of $\spn_{\R}K$ in $\R^{L}$, so that
\begin{equation}
  \dim_{\R}K^\perp_{\R}=L-k,
  \qquad
  \dim_{\R}(K')^\perp_{\R}=L-k',
\end{equation}
which proves the claim.
\end{proof}

\section{Proofs of the main results}

\subsection{Proof of Theorem~\ref{thm:class}}

\begin{proof}
The gate $U_\theta$ is a diagonal operator with the diagonal elements $e^{2\pi i\,\theta\cdot q_x}$, and a unitary $U$ satisfies $U\Hc=\Hc$ if and only if $UP=PU$.
By Lemma~\ref{lem:block}(a), $U_\theta\in\Lg$ is therefore equivalent to
\begin{equation}
  \theta\cdot(q_x-q_y)=0\ \text{in}\ \TT
  \qquad\text{for every connected pair}\ (x,y),
\end{equation}
which is the condition $\theta\in\MG^\perp$.
By Lemma~\ref{lem:block}(b), $U_\theta\in\Trv$ is equivalent to
\begin{equation}
  \theta\cdot(q_x-q_y)=0\ \text{in}\ \TT
  \qquad\text{for all}\ x,y\in\supp\Hc,
\end{equation}
which is the condition $\theta\in\MD^\perp$.

Since $U_\theta U_{\theta'}=U_{\theta+\theta'}$, the map $\theta\mapsto[U_\theta]$ is a surjective homomorphism from $\MG^\perp$ to $\Lg/\Trv$ with kernel $\MD^\perp$.
Together with Lemma~\ref{lem:dual} for $K'=\MG$ and $K=\MD$, we obtain
\begin{equation}
  \Lg/\Trv\;\cong\;\MG^\perp/\MD^\perp\;\cong\;\Hom(\MQ,\UU).
\end{equation}
The composite isomorphism sends the class $[U_\theta]$ to the character $\Phi_\theta$ of $\MQ$ defined in Eq.~\eqref{eq:Phi} for this choice of $K'$ and $K$, which is
\begin{equation}
  \Phi_\theta([q])=\theta\cdot q
  \qquad\text{for}\ q\in\MD.
\end{equation}
The charge group $\MQ$ is finitely generated, because $\MD$ is generated by finitely many vectors $q_x-q_y$.
By Eq.~\eqref{eq:dualstructure}, $\Lg/\Trv$ is finite if and only if $\rank\MQ=0$, which holds if and only if $\MQ$ is finite.
\end{proof}

\subsection{Proof of Theorem~\ref{thm:ek}}

An operator $E$ is detectable if $PEP=cP$ for some $c\in\C$, which is a linear condition on $E$~\cite{KL1997}.
The distance $d$ is the smallest number of qudits that support an undetectable operator, and the diagonal distance $\dd$ is the same quantity for operators diagonal in the product basis.

With $\ketbra{v_j}{v_j}_j=\sum_{x\in V^n}\delta_{x_j,v_j}\ketbra{x}{x}$ acting on the $j$-th qudit, the generators of the main text are the operators
\begin{equation}
  H_\theta\coloneqq\sum_{j=1}^n\sum_{v_j\in V}\theta_{j,v_j}\ketbra{v_j}{v_j}_j=\sum_{x\in V^n}(\theta\cdot q_x)\ketbra{x}{x},
  \qquad\theta\in\R^{\I}.
  \label{eq:htheta}
\end{equation}

\begin{sprop}
\label{prop:ek}
For every code, the following statements hold.
\begin{enumerate}
  \item[(a)] A generator $H_\theta$ commutes with $P$ if and only if $\theta\in{\MG}^\perp_{\R}$.
  \item[(b)] A generator $H_\theta$ that commutes with $P$ is detectable if and only if $\theta\in{\MD}^\perp_{\R}$.
  \item[(c)] The generators $H_\theta$ are detectable for all $\theta\in\R^{\I}$ if and only if $\dd\ge2$.
\end{enumerate}
\end{sprop}

\begin{proof}
(a) The operator $H_\theta$ is diagonal with the diagonal elements $\theta\cdot q_x$.
By Lemma~\ref{lem:block}(a), $H_\theta P=PH_\theta$ is equivalent to
\begin{equation}
  \theta\cdot(q_x-q_y)=0\ \text{in}\ \R
  \qquad\text{for every connected pair}\ (x,y),
\end{equation}
which is the condition $\theta\in{\MG}^\perp_{\R}$.

(b) If $H_\theta P=PH_\theta$, then $PH_\theta P=H_\theta P$, so that $PH_\theta P=cP$ is equivalent to $H_\theta P=cP$.
By Lemma~\ref{lem:block}(b), this holds for some $c$ if and only if $\theta\cdot q_x$ is constant on $\supp\Hc$, which is
\begin{equation}
  \theta\cdot(q_x-q_y)=0\ \text{in}\ \R
  \qquad\text{for all}\ x,y\in\supp\Hc.
\end{equation}
This is the condition $\theta\in{\MD}^\perp_{\R}$.

(c) Every operator $\ketbra{v_j}{v_j}_j$ is a generator, every generator is a real linear combination of these operators, and every diagonal operator on one qudit is a complex linear combination of them.
By linearity of detectability, all generators are detectable if and only if all diagonal operators on one qudit are detectable, which is $\dd\ge2$.
\end{proof}

\begin{proof}[Proof of Theorem~\ref{thm:ek}]
By Theorem~\ref{thm:class}, $\Lg/\Trv$ is finite if and only if $\rank\MQ=0$.
By Lemma~\ref{lem:rank} with $K'=\MG$ and $K=\MD$, we have
\begin{equation}
  \dim_{\R}{\MG}^\perp_{\R}-\dim_{\R}{\MD}^\perp_{\R}=\rank\MQ.
\end{equation}
Since ${\MD}^\perp_{\R}\subset{\MG}^\perp_{\R}$, we have $\rank\MQ=0$ if and only if ${\MG}^\perp_{\R}={\MD}^\perp_{\R}$.
By Proposition~\ref{prop:ek}(a) and (b), this equality holds if and only if every generator $H_\theta$ that commutes with $P$ is detectable, which is the first statement of the theorem.
If $\dd\ge2$, every generator is detectable by Proposition~\ref{prop:ek}(c), which is the second statement.
\end{proof}

The condition $\dd\ge2$ is sufficient but not necessary for the finiteness.
An example is the two-qubit code spanned by $(\ket{00}+\ket{01}+\ket{10})/\sqrt3$ and $\ket{11}$.
The operator $Z_1$ is undetectable, because its expectation values in these two states are $1/3$ and $-1$.
The differences $q_x-q_{00}$ belong to $\MG$ as follows.
\begin{align}
  q_{01}-q_{00}&\in\MG\qquad\text{since $(00,01)$ is connected},\nonumber\\
  q_{10}-q_{00}&\in\MG\qquad\text{since $(00,10)$ is connected},\nonumber\\
  q_{11}-q_{00}&=(q_{10}-q_{00})+(q_{01}-q_{00})\in\MG.
\end{align}
Hence $\MD=\MG$ and $\MQ=0$.

\subsection{Proof of Corollary~\ref{cor:ek}}

The group $\Lall$ consists of the unitaries $U=U_1\otimes\cdots\otimes U_n$ with $U\Hc=\Hc$, and $\Iall$ is its subgroup of logically trivial elements.
The group $\Iall$ is a normal subgroup of $\Lall$, because it is the kernel of the homomorphism that sends $U$ to the class of $U|_{\Hc}$ modulo global phases.
We prove that $\Lall/\Iall$ is finite if and only if every sum $H=\sum_{j=1}^nh_j$ of single-qudit Hermitian operators that commutes with $P$ is detectable.

\begin{proof}[Proof of Corollary~\ref{cor:ek}]
\textit{Necessity.}
Suppose that a sum $H=\sum_jh_j$ of single-qudit Hermitian operators commutes with $P$ and is undetectable.
Then $PHP=HP$ is not a multiple of $P$, and the restriction of $H$ to $\Hc$ has two eigenvalues $a\ne b$.
For real $t$, the unitary $e^{2\pi itH}=e^{2\pi ith_1}\otimes\cdots\otimes e^{2\pi ith_n}$ belongs to $\Lall$, and its restriction to $\Hc$ has the eigenvalues $e^{2\pi ita}$ and $e^{2\pi itb}$.
Their ratio $e^{2\pi it(a-b)}$ is not changed by a global phase and takes every value in $\UU$ as $t$ varies, so that $\Lall/\Iall$ is infinite.

\textit{Sufficiency.}
Suppose that every such sum that commutes with $P$ is detectable.
We consider the compact group $G$ and the continuous homomorphism $\mu$ from $G$ to the unitary group of $\Hphys$ defined by
\begin{equation}
  G\coloneqq\mathrm{U}(|V|)^n,
  \qquad
  \mu(u_1,\dots,u_n)\coloneqq u_1\otimes\cdots\otimes u_n,
\end{equation}
and the subgroups
\begin{equation}
  G_{\mathcal{L}}\coloneqq\{u\in G\mid\mu(u)P=P\mu(u)\},
  \qquad
  G_{\mathcal{I}}\coloneqq\{u\in G_{\mathcal{L}}\mid\mu(u)\in\Iall\}.
\end{equation}
The subgroup $G_{\mathcal{L}}$ is closed in $G$ and hence compact, and $\mu(G_{\mathcal{L}})=\Lall$.
We show that $G_{\mathcal{I}}$ contains a neighborhood of the identity of $G_{\mathcal{L}}$, which implies that $G_{\mathcal{I}}$ has finite index in $G_{\mathcal{L}}$.

Let $\mathcal N$ be the set of all $u=(u_1,\dots,u_n)\in G$ such that every eigenvalue $e^{2\pi i\phi}$ of every $u_j$ satisfies $|\phi|<1/(2n)$.
This condition is equivalent to $\|u_j-1\|<2\sin(\pi/(2n))$ in the operator norm, so that $\mathcal N$ is an open neighborhood of the identity.
For $u\in\mathcal N$, let $h_j$ be the Hermitian matrix obtained from $u_j$ by replacing each eigenvalue $e^{2\pi i\phi}$ with $\phi\in(-1/(2n),1/(2n))$, and let $H\coloneqq\sum_{j=1}^nh_j$.
Then
\begin{equation}
  \mu(u)=\bigotimes_{j=1}^ne^{2\pi ih_j}=e^{2\pi iH},
\end{equation}
and the eigenvalues of $H$ lie in $(-1/2,1/2)$.
Since $\phi\mapsto e^{2\pi i\phi}$ is injective on $(-1/2,1/2)$, distinct eigenvalues of $H$ correspond to distinct eigenvalues of $\mu(u)$, and Lagrange interpolation gives a polynomial $p$ with $H=p(\mu(u))$.

Let $u\in G_{\mathcal{L}}\cap\mathcal N$.
Since $\mu(u)$ commutes with $P$, so does $H=p(\mu(u))$.
By assumption, there is $c\in\R$ with $PHP=cP$, and with $HP=PH$ we obtain
\begin{equation}
  HP=cP,
  \qquad
  \mu(u)P=e^{2\pi iH}P=e^{2\pi ic}P.
\end{equation}
Hence $G_{\mathcal{L}}\cap\mathcal N\subset G_{\mathcal{I}}$.
A subgroup that contains a neighborhood of the identity is open, and its cosets are disjoint open sets that cover the compact group $G_{\mathcal{L}}$, so that $G_{\mathcal{I}}$ has finite index in $G_{\mathcal{L}}$.
The map $\mu$ induces a surjective homomorphism $G_{\mathcal{L}}/G_{\mathcal{I}}\to \Lall/\Iall$, and $\Lall/\Iall$ is finite.
\end{proof}

The argument for the sufficiency follows the proof of Eastin and Knill~\cite{EK2009}, with the Lie algebra replaced by the logarithm of a unitary close to the identity.
Their argument needs the detectability assumption only for the sums $H$ that commute with $P$.

\subsection{Proof of Theorem~\ref{thm:rot}}

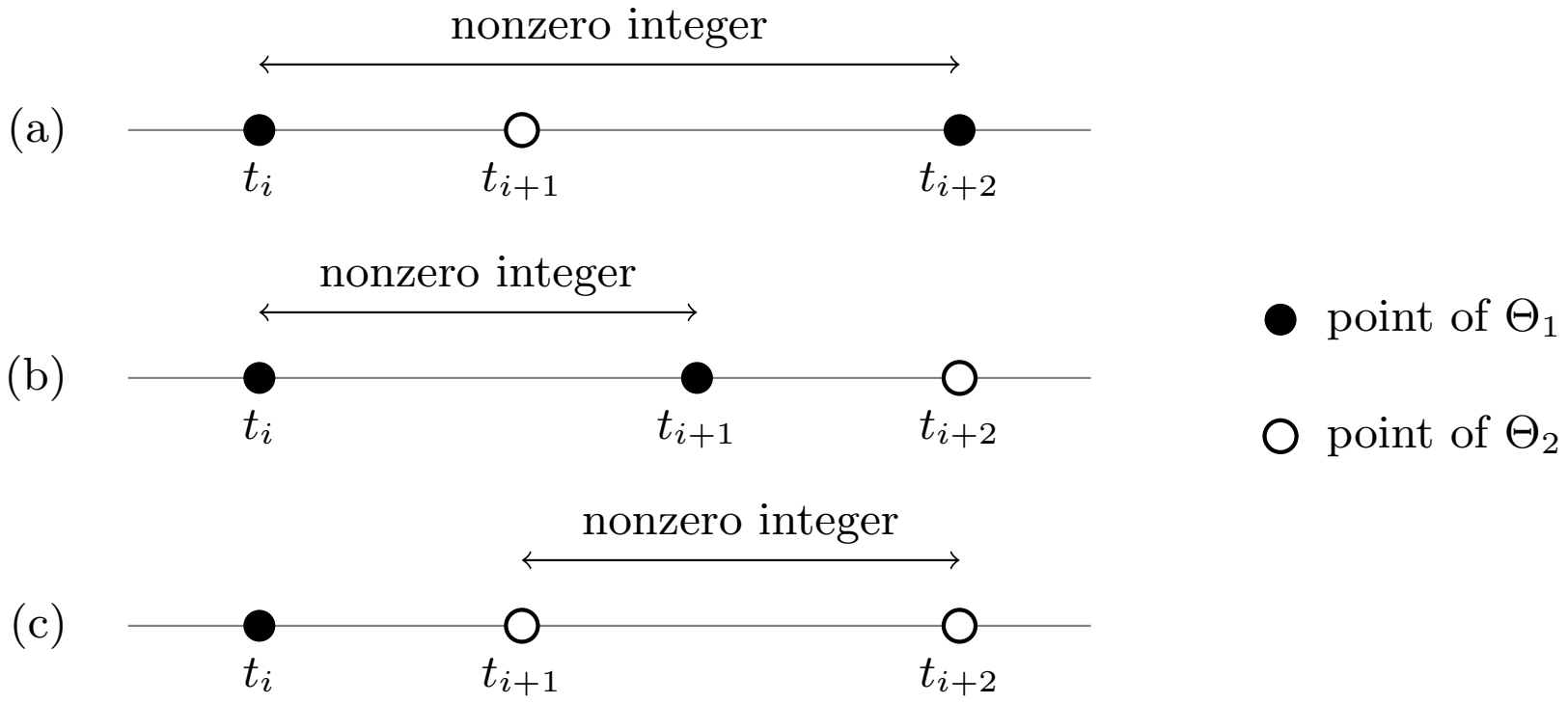
\begin{figure}[tb]
\centering
\begin{tikzpicture}[x=1cm,y=1cm,
  p1/.style={circle,fill=black,inner sep=2.2pt},
  p2/.style={circle,draw=black,fill=white,thick,inner sep=2.2pt}]
  \node[anchor=east] at (-0.6,0) {(a)};
  \draw[gray] (-0.3,0) -- (6.3,0);
  \node[p1] (a0) at (0.6,0) {};
  \node[p2] (a1) at (2.4,0) {};
  \node[p1] (a2) at (5.4,0) {};
  \node[below=3pt] at (a0) {$t_i$};
  \node[below=3pt] at (a1) {$t_{i+1}$};
  \node[below=3pt] at (a2) {$t_{i+2}$};
  \draw[<->] (0.6,0.45) -- node[above] {\small nonzero integer} (5.4,0.45);
  \begin{scope}[yshift=-1.7cm]
  \node[anchor=east] at (-0.6,0) {(b)};
  \draw[gray] (-0.3,0) -- (6.3,0);
  \node[p1] (b0) at (0.6,0) {};
  \node[p1] (b1) at (3.6,0) {};
  \node[p2] (b2) at (5.4,0) {};
  \node[below=3pt] at (b0) {$t_i$};
  \node[below=3pt] at (b1) {$t_{i+1}$};
  \node[below=3pt] at (b2) {$t_{i+2}$};
  \draw[<->] (0.6,0.45) -- node[above] {\small nonzero integer} (3.6,0.45);
  \end{scope}
  \begin{scope}[yshift=-3.4cm]
  \node[anchor=east] at (-0.6,0) {(c)};
  \draw[gray] (-0.3,0) -- (6.3,0);
  \node[p1] (c0) at (0.6,0) {};
  \node[p2] (c1) at (2.4,0) {};
  \node[p2] (c2) at (5.4,0) {};
  \node[below=3pt] at (c0) {$t_i$};
  \node[below=3pt] at (c1) {$t_{i+1}$};
  \node[below=3pt] at (c2) {$t_{i+2}$};
  \draw[<->] (2.4,0.45) -- node[above] {\small nonzero integer} (5.4,0.45);
  \end{scope}
  \node[p1] at (7.6,-1.3) {};
  \node[anchor=west] at (7.8,-1.3) {point of $\Theta_1$};
  \node[p2] at (7.6,-2.1) {};
  \node[anchor=west] at (7.8,-2.1) {point of $\Theta_2$};
\end{tikzpicture}
\caption{Three consecutive points $t_i<t_{i+1}<t_{i+2}$ of $\Theta_1\cup\Theta_2$.
Two of the three points belong to the same set, and their difference is a nonzero integer.
In each of the cases (a), (b), and (c), and in the cases with $\Theta_1$ and $\Theta_2$ exchanged, $t_{i+2}-t_i\ge1$.}
\label{fig:three}
\end{figure}

\begin{proof}
Subtracting from the angles of the $j$-th qudit a constant that does not depend on $v_j$ multiplies $U_\theta$ by a scalar, so that the gate remains logical with the same logical phase differences and the same widths.
For every $j$, we subtract the initial point of the shortest arc that contains the angles of the $j$-th qudit.
The angles are then represented by real numbers with $0\le\theta_{j,v_j}\le w_j$ for all $j$ and $v_j\in V$, and we regard $\theta$ as an element of $\R^{\I}$.
Since $\theta\cdot q_x=\sum_{j=1}^n\theta_{j,x_j}$, we obtain
\begin{equation}
  0\le\theta\cdot q_x\le W(\theta)\qquad\text{for all}\ x\in V^n.
  \label{eq:range}
\end{equation}

Let $\ket*{\bar\psi_1},\ket*{\bar\psi_2}\in\Hc$ be normalized eigenvectors of $U_\theta$ with
\begin{equation}
  U_\theta\ket*{\bar\psi_l}=e^{2\pi i\alpha_l}\ket*{\bar\psi_l},
  \qquad l=1,2,
  \qquad\delta=\alpha_2-\alpha_1\ne0.
\end{equation}
We set
\begin{equation}
  \Theta_l\coloneqq\{\theta\cdot q_x\mid\braket{x}{\bar\psi_l}\ne0\}\subset\R,\qquad l=1,2.
\end{equation}
Since $U_\theta\ket{x}=e^{2\pi i\,\theta\cdot q_x}\ket{x}$, every point $t\in\Theta_l$ satisfies $e^{2\pi it}=e^{2\pi i\alpha_l}$.
Two points of the same set therefore differ by an integer, and a point of $\Theta_1$ and a point of $\Theta_2$ differ by $\pm\delta$ modulo $\Z$.
In particular, $\Theta_1\cap \Theta_2=\emptyset$.

We show that
\begin{equation}
  |\Theta_1|+|\Theta_2|\ge\dd+1.
  \label{eq:count}
\end{equation}
Let $p$ be the Lagrange interpolating polynomial of degree at most $|\Theta_1|+|\Theta_2|-1$ that vanishes on $\Theta_1$ and equals unity on $\Theta_2$.
With $H_\theta$ of Eq.~\eqref{eq:htheta}, the operator
\begin{equation}
  p(H_\theta)=\sum_{x\in V^n}p(\theta\cdot q_x)\ketbra{x}{x}
\end{equation}
satisfies
\begin{equation}
  \mel{\bar\psi_l}{p(H_\theta)}{\bar\psi_l}=\sum_{x\in V^n}p(\theta\cdot q_x)\,|\braket{x}{\bar\psi_l}|^2
  =\begin{cases}0,&l=1,\\1,&l=2.\end{cases}
  \label{eq:expect}
\end{equation}

The power $H_\theta^k$ is a sum of products of $k$ operators $\ketbra{v_j}{v_j}_j$, and each product is a diagonal operator on at most $k$ qudits.
Hence $p(H_\theta)$ is a sum of diagonal operators on at most $|\Theta_1|+|\Theta_2|-1$ qudits.
If $\dd\ge|\Theta_1|+|\Theta_2|$, all of them are detectable, and so is $p(H_\theta)$ by linearity.
Then $p(H_\theta)$ has the same expectation value in $\ket*{\bar\psi_1}$ and $\ket*{\bar\psi_2}$, which contradicts Eq.~\eqref{eq:expect}.
Therefore $\dd<|\Theta_1|+|\Theta_2|$.

By Eqs.~\eqref{eq:count} and \eqref{eq:range}, we can choose $\dd+1$ points of $\Theta_1\cup\Theta_2$ with $0\le t_0<t_1<\cdots<t_{\dd}\le W(\theta)$.
We claim that
\begin{equation}
  t_{i+1}-t_i\ge\|\delta\|,\qquad t_{i+2}-t_i\ge1.
\end{equation}
The difference of two distinct points of $\Theta_1\cup\Theta_2$ is a nonzero integer or a real number equal to $\pm\delta$ modulo $\Z$, and in both cases its absolute value is at least $\|\delta\|$.
Among three consecutive points $t_i<t_{i+1}<t_{i+2}$, two belong to the same set $\Theta_l$, and their difference is a nonzero integer (Fig.~\ref{fig:three}).
These two points lie between $t_i$ and $t_{i+2}$, which gives $t_{i+2}-t_i\ge1$.

We group the differences of consecutive points in pairs.
For even $\dd$, we obtain
\begin{equation}
  W(\theta)\ge t_{\dd}-t_0=\sum_{i=1}^{\dd/2}(t_{2i}-t_{2i-2})\ge\frac{\dd}{2},
\end{equation}
and for odd $\dd$,
\begin{equation}
  W(\theta)\ge t_{\dd}-t_0=\sum_{i=1}^{(\dd-1)/2}(t_{2i}-t_{2i-2})+(t_{\dd}-t_{\dd-1})\ge\frac{\dd-1}{2}+\|\delta\|.
\end{equation}
This proves Eq.~\eqref{eq:bound}.
\end{proof}

The right-hand side of Eq.~\eqref{eq:bound} is nondecreasing in $\dd$, because replacing $\dd$ by $\dd+1$ increases it by $\|\delta\|$ for even $\dd$ and by $1-\|\delta\|$ for odd $\dd$.
Since $d\le\dd$, Eq.~\eqref{eq:bound} also holds with $\dd$ replaced by $d$.

\begin{scor}
\label{cor:conseq}
Let $U_\theta\in \Lg$ have a logical phase difference $\delta$.
\begin{enumerate}
  \item[(a)] $\dd\le2W(\theta)+1-2\|\delta\|$.
  \item[(b)] If $\dd\ge2$, then $W(\theta)\ge1$.
  \item[(c)] For qubits, if $\theta_{j,1}-\theta_{j,0}=\pm1/N$ for all $j$ with an integer $N\ge2$, then
  \begin{equation}
    n\ge
    \begin{cases}
      \dfrac{N\dd}{2} & \text{if $\dd$ is even},\\[2ex]
      \dfrac{N(\dd-1)}{2}+N\|\delta\| & \text{if $\dd$ is odd}.
    \end{cases}
  \end{equation}
\end{enumerate}
\end{scor}

\begin{proof}
(a) For odd $\dd$, Eq.~\eqref{eq:bound} is $W(\theta)\ge(\dd-1)/2+\|\delta\|$.
For even $\dd$, it is $W(\theta)\ge\dd/2$, and $1-2\|\delta\|\ge0$.

(b) The right-hand side of Eq.~\eqref{eq:bound} is nondecreasing in $\dd$ and equals unity for $\dd=2$.

(c) For qubits, $w_j=\|\theta_{j,1}-\theta_{j,0}\|=1/N$, so that $W(\theta)=n/N$.
\end{proof}

For $N=8$ and $\|\delta\|=1/8$, part (c) gives $n\ge4\dd$ for even $\dd$ and $n\ge4\dd-3$ for odd $\dd$, which implies the bound $\dd\le(n+3)/4$ of the main text.

\section{Tightness of the bound}

\subsection{The four-qubit code}

We show that the four-qubit code of Eq.~\eqref{eq:fourqubit} has $\dd=3$, $d=2$, and $\MQ\cong\Z_3$, and that the gate $\diag(1,e^{2\pi i/3})^{\otimes4}$ acts as the logical gate $\diag(1,e^{2\pi i/3})$ and satisfies the bound of Eq.~\eqref{eq:bound} with equality.

For distinct $i,j,k$, a direct computation shows that
\begin{equation}
  PZ_iP=0,\qquad PZ_iZ_jP=\tfrac13P,\qquad
  PZ_iZ_jZ_kP=\tfrac23\left(\ketbra{\bar0}{\bar0}-\ketbra{\bar1}{\bar1}\right).
\end{equation}
The diagonal operators on two qubits $i,j$ are spanned by $1$, $Z_i$, $Z_j$, and $Z_iZ_j$, which are detectable.
The operator $Z_iZ_jZ_k$ is undetectable, so that $\dd=3$.

We also have
\begin{equation}
  PX_iP=PY_iP=0,
\end{equation}
which gives $d\ge2$ together with $PZ_iP=0$.
For $i\ne j$, we have
\begin{equation}
  \mel{\bar0}{X_iZ_j}{\bar1}=-\frac{\sqrt2}{3},
\end{equation}
so that $d=2$.

A pair $(x,y)$ is connected if the weights $|x|$ and $|y|$ both lie in $\{0,3\}$ or both lie in $\{1,4\}$, so that $q_x-q_y\in\MG$ for such a pair.
Figure~\ref{fig:fourqubit} shows the support and the connected pairs.
\begin{figure}[tb]
\centering
\begin{tikzpicture}[x=1cm,y=1cm,
  p1/.style={circle,fill=black,inner sep=2.2pt},
  p2/.style={circle,draw=black,fill=white,thick,inner sep=2.2pt},
  p3/.style={circle,fill=gray,inner sep=2.2pt}]
  \draw[rounded corners=12pt,thick] (-3.05,-3.45) rectangle (12.35,3.7);
  \node[anchor=west] at (-2.8,3.3) {$\Hphys$};
  \foreach \y/\s in {2.1/0011,1.4/0101,0.7/0110,0/1001,-0.7/1010,-1.4/1100}
    \node[p3,label={[label distance=1pt]0:{\small$\s$}}] at (10.55,\y) {};
  \node at (11,-2.3) {\small$|x|=2$};
  \draw[rounded corners=10pt,thick] (-2.65,-3.05) rectangle (9.65,2.95);
  \node[anchor=west] at (-2.4,2.5) {$\MD$};
  \fill[gray!15,rounded corners=8pt] (-2.25,-2.7) rectangle (2.25,2.05);
  \fill[gray!15,rounded corners=8pt] (4.75,-2.7) rectangle (9.25,2.05);
  \node[anchor=west] at (-2.1,1.7) {$\MG$};
  \node[anchor=east] at (9.1,1.7) {$\MG$};
  \foreach \a/\b in {0/72,0/144,0/216,0/288,72/144,72/216,72/288,144/216,144/288,216/288}
    \draw[gray] (\a:1.3) -- (\b:1.3);
  \node[p1,label={[label distance=0pt]-60:{\small$0000$}}] (z) at (0:1.3) {};
  \node[p1,label={[label distance=1pt]72:{\small$0111$}}] at (72:1.3) {};
  \node[p1,label={[label distance=1pt]144:{\small$1011$}}] at (144:1.3) {};
  \node[p1,label={[label distance=1pt]216:{\small$1101$}}] at (216:1.3) {};
  \node[p1,label={[label distance=1pt]288:{\small$1110$}}] at (288:1.3) {};
  \node at (0,-2.3) {\small$|x|\in\{0,3\}$};
  \begin{scope}[xshift=7cm]
  \foreach \a/\b in {180/108,180/36,180/-36,180/-108,108/36,108/-36,108/-108,36/-36,36/-108,-36/-108}
    \draw[gray] (\a:1.3) -- (\b:1.3);
  \node[p2,label={[label distance=0pt]-120:{\small$1111$}}] (o) at (180:1.3) {};
  \node[p2,label={[label distance=1pt]108:{\small$1000$}}] at (108:1.3) {};
  \node[p2,label={[label distance=1pt]36:{\small$0100$}}] at (36:1.3) {};
  \node[p2,label={[label distance=1pt]-36:{\small$0010$}}] at (-36:1.3) {};
  \node[p2,label={[label distance=1pt]-108:{\small$0001$}}] at (-108:1.3) {};
  \node at (0,-2.3) {\small$|x|\in\{1,4\}$};
  \end{scope}
  \draw[dashed,thick,->,shorten <=3pt,shorten >=3pt] (z) -- node[above] {\small$q_{1111}-q_{0000}$} (o);
\end{tikzpicture}
\caption{Support of the four-qubit code of Eq.~\eqref{eq:fourqubit}.
The circles are the basis states $\ket{x}$ of $\Hphys$.
The black and white circles are the states with $x\in\supp\Hc$, and the gray circles are the remaining states, which have $|x|=2$.
A line joins each connected pair.
The differences $q_x-q_y$ of the states within each shaded region generate $\MG$, and the differences of all states in the region labeled $\MD$ generate $\MD$.}
\label{fig:fourqubit}
\end{figure}
The charge group $\MQ$ is therefore generated by the class $[q_{1111}-q_{0000}]$, and $[q_x-q_{0000}]=[q_{1111}-q_{0000}]$ for every $x$ with $|x|\in\{1,4\}$.
Since the pair $(x,0000)$ is connected for every $x$ with $|x|=3$, we have
\begin{equation}
  3(q_{1111}-q_{0000})=\sum_{|x|=3}(q_x-q_{0000})\in\MG,
\end{equation}
so that $3[q_{1111}-q_{0000}]=0$.
This class is nonzero, because the homomorphism $q\mapsto\sum_jq_{j,1}\bmod3$ vanishes on $\MG$ and equals unity on $q_{1111}-q_{0000}$.
We therefore obtain
\begin{equation}
  \MQ=\{0,\ [q_{1111}-q_{0000}],\ 2[q_{1111}-q_{0000}]\}\cong\Z_3.
\end{equation}

By Theorem~\ref{thm:class}, the group of logical actions is $\Lg/\Trv\cong\Z_3$.
It is generated by the logical gate $\diag(1,e^{2\pi i/3})$, which is implemented by $\diag(1,e^{2\pi i/3})^{\otimes4}$.
As for the bound, every qubit has the width $w_j=1/3$ and the logical phase difference is $\delta=1/3$, so that $W(\theta)=4/3=(\dd-1)/2+\|\delta\|$.

\subsection{Permutation-invariant codes}

We construct permutation-invariant codes with $\dd=\ell$ for every integer $\ell\ge1$ and show that they satisfy the bound of Eq.~\eqref{eq:bound} with equality.
For integers $N\ge2$, $\ell\ge1$, $1\le M<N$, and $0\le k\le\ell$, we define
\begin{equation}
  n_k\coloneqq
  \begin{cases}
    \dfrac{kN}{2} & \text{if $k$ is even},\\[2ex]
    \dfrac{(k-1)N}{2}+M & \text{if $k$ is odd},
  \end{cases}
\end{equation}
and
\begin{equation}
  n\coloneqq n_\ell,\qquad
  \lambda_k\coloneqq\prod_{\substack{0\le j\le\ell\\j\ne k}}(n_k-n_j)^{-1},\qquad
  s\coloneqq\sum_{k\ \mathrm{even}}|\lambda_k|.
\end{equation}
The points $0=n_0<n_1<\cdots<n_\ell=n$ alternate between the residues $0$ and $M$ modulo $N$.
Since $n_k-n_j$ is positive for $j<k$ and negative for $j>k$, the coefficients satisfy
\begin{equation}
  \lambda_k=(-1)^{\ell-k}|\lambda_k|.
  \label{eq:sign}
\end{equation}
The Dicke state of $n$ qubits with weight $w$ is defined as
\begin{equation}
  \Dk nw\coloneqq\binom nw^{-1/2}\sum_{\substack{x\in\{0,1\}^n\\|x|=w}}\ket{x},
\end{equation}
where $|x|$ is the Hamming weight of $x$ and $\binom nw$ is the binomial coefficient.
This state is invariant under any permutation of the qubits.

We first show two properties of the coefficients $\lambda_k$ and a property of the Dicke states.

\begin{slem}[Interpolation coefficients and Dicke states]
\label{lem:pi}
The coefficients $\lambda_k$ and the Dicke states $\Dk nw$ have the following properties.
\begin{enumerate}
  \item[(a)] Every polynomial $f$ of degree less than $\ell$ satisfies
  \begin{equation}
    \sum_{k=0}^\ell\lambda_kf(n_k)=0.
    \label{eq:lagrange}
  \end{equation}
  \item[(b)] The coefficients $\lambda_k$ satisfy
  \begin{equation}
    \sum_{k\ \mathrm{odd}}|\lambda_k|=\sum_{k\ \mathrm{even}}|\lambda_k|=s.
    \label{eq:evenodd}
  \end{equation}
  \item[(c)] For every operator $E$ on $t$ qubits, the expectation value $\mel*{D^n_w}{E}{D^n_w}$ is a polynomial in $w$ of degree at most $t$.
\end{enumerate}
\end{slem}

\begin{proof}
(a) Every polynomial $f$ of degree at most $\ell$ agrees with its Lagrange interpolation on the points $n_0,\dots,n_\ell$,
\begin{equation}
  f(z)=\sum_{k=0}^\ell f(n_k)\prod_{\substack{0\le j\le\ell\\j\ne k}}\frac{z-n_j}{n_k-n_j}.
\end{equation}
The coefficient of $z^\ell$ on the right-hand side is $\sum_k\lambda_kf(n_k)$, which vanishes if the degree of $f$ is less than $\ell$.

(b) For $f=1$, Eq.~\eqref{eq:lagrange} reads $\sum_k\lambda_k=0$.
By Eq.~\eqref{eq:sign}, the sums of $|\lambda_k|$ over odd $k$ and over even $k$ agree.

(c) Since the Dicke states are permutation invariant, we can take the $t$ qubits to be the first $t$ qubits, and $E$ is a linear combination of the operators $\ketbra{a}{b}\otimes1$ with $a,b\in\{0,1\}^t$.
The state $\Dk nw$ is the uniform superposition of the $\binom nw$ strings of weight $w$, and $\binom{n-t}{w-|a|}$ of them begin with $a$, so that
\begin{align}
  \mel{D^n_w}{\bigl(\ketbra{a}{b}\otimes1\bigr)}{D^n_w}
  &=\delta_{|a|,|b|}\binom{n-t}{w-|a|}\binom nw^{-1}\nonumber\\
  &=\delta_{|a|,|b|}\frac{(n-t)!}{n!}\prod_{i=0}^{|a|-1}(w-i)\prod_{i=0}^{t-|a|-1}(n-w-i).
\end{align}
The right-hand side is a polynomial in $w$ of degree at most $t$.
\end{proof}

Using these quantities, we define the code states
\begin{equation}
  \ket{\bar0}\coloneqq\frac1{\sqrt s}\sum_{k\ \mathrm{even}}\sqrt{|\lambda_k|}\,\Dk{n}{n_k},\qquad
  \ket{\bar1}\coloneqq\frac1{\sqrt s}\sum_{k\ \mathrm{odd}}\sqrt{|\lambda_k|}\,\Dk{n}{n_k}.
  \label{eq:picode}
\end{equation}
They are superpositions of Dicke states and are therefore permutation invariant.
They are orthonormal, because Dicke states of different weights are orthogonal and Eq.~\eqref{eq:evenodd} holds.

We consider the transversal diagonal gate
\begin{equation}
  U_\theta\coloneqq\diag(1,e^{2\pi i/N})^{\otimes n}=\sum_{x\in\{0,1\}^n}e^{2\pi i|x|/N}\ketbra{x}{x}.
  \label{eq:pigate}
\end{equation}
We first show that $U_\theta$ acts on the code as the logical gate $\diag(1,e^{2\pi iM/N})$.
The gate $U_\theta$ multiplies a Dicke state of weight $w$ by $e^{2\pi iw/N}$, and the weights satisfy
\begin{equation}
  n_k\equiv
  \begin{cases}
    0 & \text{if $k$ is even},\\
    M & \text{if $k$ is odd}
  \end{cases}
  \pmod N.
\end{equation}
We therefore obtain
\begin{equation}
  U_\theta\ket{\bar0}=\ket{\bar0},\qquad
  U_\theta\ket{\bar1}=e^{2\pi iM/N}\ket{\bar1}.
\end{equation}

We next show that the code has $\dd\ge\ell$.
Let $E$ be a diagonal operator on $t<\ell$ qubits.
Since $E$ preserves the weight, we have
\begin{equation}
  \mel{D^n_{n_k}}{E}{D^n_{n_{k'}}}=0\quad\text{for $k\ne k'$}.
  \label{eq:pioff}
\end{equation}
The off-diagonal matrix elements $\mel*{\bar0}{E}{\bar1}$ and $\mel*{\bar1}{E}{\bar0}$ therefore vanish, and the diagonal matrix elements are
\begin{align}
  \mel{\bar0}{E}{\bar0}&=\frac1s\sum_{k\ \mathrm{even}}|\lambda_k|\mel{D^{n}_{n_k}}{E}{D^{n}_{n_k}},\nonumber\\
  \mel{\bar1}{E}{\bar1}&=\frac1s\sum_{k\ \mathrm{odd}}|\lambda_k|\mel{D^{n}_{n_k}}{E}{D^{n}_{n_k}}.
\end{align}
By Eq.~\eqref{eq:sign}, we have $|\lambda_k|=(-1)^\ell\lambda_k$ for even $k$ and $|\lambda_k|=-(-1)^\ell\lambda_k$ for odd $k$, so that
\begin{equation}
  \mel{\bar0}{E}{\bar0}-\mel{\bar1}{E}{\bar1}=\frac{(-1)^\ell}{s}\sum_{k=0}^\ell\lambda_k\mel{D^{n}_{n_k}}{E}{D^{n}_{n_k}}.
  \label{eq:pidiag}
\end{equation}
By Lemma~\ref{lem:pi}(c), $f(w)\coloneqq\mel*{D^n_w}{E}{D^n_w}$ is a polynomial in $w$ of degree at most $t<\ell$.
Lemma~\ref{lem:pi}(a) then shows that the right-hand side of Eq.~\eqref{eq:pidiag} vanishes.
The operator $E$ is therefore detectable.

We also show that the code has $d\ge\ell$ if $\ell\le M\le N-\ell$.
In this case, two distinct weights $n_k$ and $n_{k'}$ satisfy
\begin{equation}
  |n_k-n_{k'}|\ge\min(M,N-M)\ge\ell,
\end{equation}
and an arbitrary operator $E$ on $t<\ell$ qubits changes the weight by at most $t$.
Equation~\eqref{eq:pioff} therefore holds for every operator $E$ on $t<\ell$ qubits.
The argument for the diagonal operators uses only Eq.~\eqref{eq:pioff} and Lemma~\ref{lem:pi}, so that every operator $E$ on $t<\ell$ qubits is detectable.
Since $\dd\ge d$ by definition, we obtain $\dd\ge d\ge\ell$ in this case.

Finally, we show that the code has $\dd\le\ell$.
The gate $U_\theta$ of Eq.~\eqref{eq:pigate} rotates every qubit by $1/N$ and has the logical phase difference $\delta\coloneqq M/N$.
Theorem~\ref{thm:rot} therefore gives
\begin{equation}
  \frac nN\ge
  \begin{cases}
    \dfrac{\dd}{2} & \text{if $\dd$ is even},\\[2ex]
    \dfrac{\dd-1}{2}+\|\delta\| & \text{if $\dd$ is odd}.
  \end{cases}
  \label{eq:pibound}
\end{equation}
The left-hand side is the total rotation angle
\begin{equation}
  W=\frac nN=\frac{n_\ell}N=
  \begin{cases}
    \dfrac{\ell}{2} & \text{if $\ell$ is even},\\[2ex]
    \dfrac{\ell-1}{2}+\delta & \text{if $\ell$ is odd}.
  \end{cases}
  \label{eq:piW}
\end{equation}
The right-hand side of Eq.~\eqref{eq:pibound} is nondecreasing in $\dd$, and its value at $\dd=\ell+1$ is larger than $W$ of Eq.~\eqref{eq:piW}, because $\|\delta\|>0$ and $\delta<1$.
Equation~\eqref{eq:pibound} therefore gives $\dd\le\ell$.
Together with $\dd\ge\ell$, we obtain
\begin{equation}
  \dd=\ell,
\end{equation}
and $d=\dd=\ell$ if $\ell\le M\le N-\ell$.

With $\dd=\ell$, the bound of Eq.~\eqref{eq:pibound} reads
\begin{equation}
  W\ge
  \begin{cases}
    \dfrac{\ell}{2} & \text{if $\ell$ is even},\\[2ex]
    \dfrac{\ell-1}{2}+\|\delta\| & \text{if $\ell$ is odd}.
  \end{cases}
\end{equation}
Since $\|\delta\|=\delta$ for $M\le N/2$, Eq.~\eqref{eq:piW} satisfies this bound with equality if $\ell$ is even or $M\le N/2$.
For odd $\ell$ and $M>N/2$, the code with $M$ replaced by $N-M$ and with $\ket*{\bar0}$ and $\ket*{\bar1}$ exchanged satisfies the bound with equality for the same $\delta$.

We comment on the relation of the codes of Eq.~\eqref{eq:picode} to the literature.
For all parameters, these codes arise from the construction of Movassagh and Ouyang~\cite{MO2020,Ouyang2014}, which chooses separated Dicke weights and determines the coefficients from the kernel of the matrix of expectation values.
For odd $\ell$ and even $N$, the codes agree with the codes of Ref.~\cite{OJB2024}, where the distance was shown to be at least $\ell$ for $\ell\le M\le N-\ell$.

\subsection{The transversal $T$ gate}

We apply the construction of Eq.~\eqref{eq:picode} to the transversal $T$ gate, which corresponds to $N=8$ and $M=1$.
In this case, we obtain a qubit code with one logical qubit and arbitrary diagonal distance $\dd\ge1$ on
\begin{equation}
  n=
  \begin{cases}
    4\dd & \text{if $\dd$ is even},\\
    4\dd-3 & \text{if $\dd$ is odd}
  \end{cases}
\end{equation}
qubits, on which $T^{\otimes n}$ acts as a logical $T$ gate.
The bound $\dd\le(n+3)/4$ of the main text is therefore tight for every odd $\dd$.
However, these codes have the distance $d=1$, because $X_1$ is undetectable.

We next consider qubit codes with $d\ge2$ on which $T^{\otimes n}$ is a logical gate with a logical phase difference $\delta=1/8$.
We show that these codes have $n\ge9$ and that this bound is tight.

Corollary~\ref{cor:conseq}(c) gives $n\ge8$, and we exclude $n=8$.
The gate $T^{\otimes8}$ multiplies a computational basis state $\ket{x}$ with $x\in\{0,1\}^8$ by $e^{2\pi i|x|/8}$, so that an eigenvector of $T^{\otimes8}$ is a superposition of basis states $\ket{x}$ whose weights $|x|$ agree modulo 8.
Let $\ket*{\bar\psi_1}$ and $\ket*{\bar\psi_2}$ be normalized eigenvectors in the code with the logical phase difference $1/8$.
Without loss of generality, we assume that the eigenvalue of $\ket*{\bar\psi_2}$ is $e^{2\pi i/8}$ times the eigenvalue of $\ket*{\bar\psi_1}$.
There is then an integer $0\le w_0\le7$ such that every basis state $\ket{x}$ in the two states satisfies
\begin{equation}
  |x|\equiv
  \begin{cases}
    w_0 \pmod 8 & \text{for $\ket*{\bar\psi_1}$},\\
    w_0+1 \pmod 8 & \text{for $\ket*{\bar\psi_2}$}.
  \end{cases}
\end{equation}

We use the detectability of the operators $\ketbra{1_j}{1_j}$, which holds for every $j$ since $d\ge2$.
Their sum multiplies a basis state $\ket{x}$ by its weight $|x|$, and we obtain
\begin{equation}
  \mel{\bar\psi_1}{\bigl(\textstyle\sum_{j=1}^8\ketbra{1_j}{1_j}\bigr)}{\bar\psi_1}=\mel{\bar\psi_2}{\bigl(\textstyle\sum_{j=1}^8\ketbra{1_j}{1_j}\bigr)}{\bar\psi_2}.
  \label{eq:weightexp}
\end{equation}

We first exclude the case $1\le w_0\le6$.
In this case, the basis states in $\ket*{\bar\psi_1}$ have the weight $w_0$ and the basis states in $\ket*{\bar\psi_2}$ have the weight $w_0+1$.
The two sides of Eq.~\eqref{eq:weightexp} are then $w_0$ and $w_0+1$, which excludes this case.

We next exclude the case $w_0=0$.
In this case, we have
\begin{equation}
  \ket{\bar\psi_1}=\alpha\ket{0^8}+\beta\ket{1^8},\qquad
  \ket{\bar\psi_2}=\sum_{j=1}^8\gamma_j\ket{e_j},
\end{equation}
where $\alpha,\beta,\gamma_j\in\C$ and $e_j$ is the bit string of weight one with a one at the $j$-th qubit.
The normalization of the two states, the detectability of $X_j$ for every $j$, and Eq.~\eqref{eq:weightexp} require
\begin{equation}
  \left\{
  \begin{aligned}
    1&=|\alpha|^2+|\beta|^2=\sum_{j=1}^8|\gamma_j|^2,\\
    0&=\mel{\bar\psi_1}{X_j}{\bar\psi_2}=\bar\alpha\gamma_j,\\
    0&=8|\beta|^2-\sum_{j=1}^8|\gamma_j|^2.
  \end{aligned}
  \right.
\end{equation}
These conditions are incompatible.
The first condition gives $\gamma_j\ne0$ for some $j$, the second condition then gives $\alpha=0$, and the first condition gives $|\beta|^2=1$, whereas the first and third conditions give $|\beta|^2=1/8$.

For $w_0=7$, we use that $X^{\otimes8}T^{\otimes8}X^{\otimes8}$ equals $(T^{\otimes8})^\dagger$ up to a phase.
Replacing the code by its image under $X^{\otimes8}$ and the pair of states by $(X^{\otimes8}\ket*{\bar\psi_2},X^{\otimes8}\ket*{\bar\psi_1})$ preserves the distance and the logical phase difference $1/8$, and it reduces this case to $w_0=0$.
The three cases together exclude $n=8$, and we obtain $n\ge9$.

The bound $n\ge9$ is tight for the code spanned by the states
\begin{equation}
  \ket{\bar0}\coloneqq\frac1{\sqrt8}\ket{1^9}+\sqrt{\frac{7}{72}}\sum_{i=1}^9\ket{e_i},\qquad
  \ket{\bar1}\coloneqq\frac1{\sqrt{18}}\sum_{i=1}^9\bigl(\ket{e_{i,i+1}}-\ket{e_{i,i+2}}\bigr),
\end{equation}
where $e_{i,k}$ is the bit string with ones at the qubits $i$ and $k$ modulo 9.
We can show by a direct computation that these states satisfy the Knill--Laflamme conditions for all single-qubit operators.

Finally, we consider qubit codes with $d\ge3$.
For an integer $N\ge2$, we write $U_N\coloneqq\diag(1,e^{2\pi i/N})$.
We derive a bound for the gates $U_N^{\pm1}$, which gives $n\ge11$ for the $T$ gate.

\begin{sprop}
\label{prop:nplus3}
Let $N\ge4$ be an integer.
If $\bigotimes_{j=1}^nU_N^{\varepsilon_j}$ with $\varepsilon_j\in\{1,-1\}$ is a logical gate of a qubit code with $d\ge3$ and has a logical phase difference $\delta$ with $\|\delta\|=1/N$, then $n\ge N+3$.
\end{sprop}

\begin{proof}
Conjugating the qubits with $\varepsilon_j=-1$ by $X$ changes the gate into $U_N^{\otimes n}$ up to a scalar, and it preserves the distance and the logical phase differences.
We therefore assume $\varepsilon_j=1$ for every $j$ without loss of generality.

Suppose that $n\le N+2$.
We first reduce this case to $n=N+2$.
We append $m\coloneqq N+2-n$ qubits in the state $\ket{0}$ and replace every code state $\ket*{\bar\psi}$ by $\ket*{\bar\psi}\otimes\ket{0^m}$.
Since $U_N\ket{0}=\ket{0}$, the gate $U_N^{\otimes(N+2)}$ acts on the new code states with the same eigenvalues.
For an operator $E$ on at most two qubits and code states $\ket*{\bar\psi}$ and $\ket*{\bar\psi'}$, we have
\begin{equation}
  \bigl(\bra{\bar\psi}\otimes\bra{0^m}\bigr)E\bigl(\ket{\bar\psi'}\otimes\ket{0^m}\bigr)=\mel{\bar\psi}{E'}{\bar\psi'},\qquad
  E'\coloneqq\mel{0^m}{E}{0^m},
\end{equation}
where $E'$ acts on at most two of the original qubits and is therefore detectable.
The new code thus satisfies the Knill--Laflamme conditions for all operators on at most two qubits, and we assume $n=N+2$ in the following.

Let $\ket*{\bar\psi_1}$ and $\ket*{\bar\psi_2}$ be normalized eigenvectors in the code with the given phase difference.
Without loss of generality, we assume that the eigenvalue of $\ket*{\bar\psi_2}$ is $e^{2\pi i/N}$ times the eigenvalue of $\ket*{\bar\psi_1}$.
There is then an integer $0\le w_0\le N-1$ such that every basis state $\ket{x}$ in the two states satisfies
\begin{equation}
  |x|\equiv
  \begin{cases}
    w_0 \pmod N & \text{for $\ket*{\bar\psi_1}$},\\
    w_0+1 \pmod N & \text{for $\ket*{\bar\psi_2}$}.
  \end{cases}
\end{equation}
The span of the two states inherits the Knill--Laflamme conditions.

Let $\Omega_1,\Omega_2\subset\{0,\dots,n\}$ be the sets of the weights that occur in the two states.
We define the weight counting operator
\begin{equation}
  \hat w\coloneqq\sum_{j=1}^n\ketbra{1_j}{1_j},
\end{equation}
which multiplies a basis state $\ket{x}$ by its weight $|x|$.
For a polynomial $p$ of degree at most two, $p(\hat w)$ is a sum of operators on at most two qubits, so that $\mel*{\bar\psi_1}{p(\hat w)}{\bar\psi_1}=\mel*{\bar\psi_2}{p(\hat w)}{\bar\psi_2}$.
If $|\Omega_1|+|\Omega_2|\le3$, interpolation gives such a $p$ that vanishes on $\Omega_1$ and equals unity on $\Omega_2$, which is a contradiction.
Hence $|\Omega_1|+|\Omega_2|\ge4$.

We next determine the sets $\Omega_1$ and $\Omega_2$.
For $n=N+2$ and $N\ge4$, the inequality $|\Omega_1|+|\Omega_2|\ge4$ and the condition on $|x|$ modulo $N$ leave two cases
\begin{equation}
  (\Omega_1,\Omega_2)=\bigl(\{0,N\},\{1,N+1\}\bigr)\quad\text{or}\quad\bigl(\{1,N+1\},\{2,N+2\}\bigr).
\end{equation}
The operator $X^{\otimes n}$ together with the exchange of the two states maps the second case to the first.
We therefore assume the first case and write
\begin{equation}
  \ket{\bar\psi_1}=\alpha\ket{0^n}+\ket*{\psi_1^{(N)}},\qquad
  \ket{\bar\psi_2}=\sum_{i=1}^n\gamma_i\ket{e_i}+\ket*{\psi_2^{(N+1)}},
\end{equation}
where the superscripts denote the weights, $\alpha\ne0$, and not all $\gamma_i$ vanish.

We define the operator
\begin{equation}
  \mathcal{O}_i\coloneqq\ketbra{0_i}{1_i}(N+1-\hat w)=N\ketbra{0_i}{1_i}-\sum_{j\ne i}\ketbra{0_i}{1_i}\otimes\ketbra{1_j}{1_j},
\end{equation}
which is a sum of operators on at most two qubits, so that $\mel*{\bar\psi_1}{\mathcal{O}_i}{\bar\psi_2}=0$.
On the other hand, $\ket{e_k}$ and $\ket*{\psi_2^{(N+1)}}$ are eigenvectors of $\hat w$ with eigenvalues $1$ and $N+1$, so that $\mathcal{O}_i\ket*{\bar\psi_2}=N\gamma_i\ket*{0^n}$ and $\mel*{\bar\psi_1}{\mathcal{O}_i}{\bar\psi_2}=N\bar\alpha\gamma_i$.
Hence all $\gamma_i$ vanish, which is a contradiction.
The assumption $n\le N+2$ is therefore excluded, and we obtain $n\ge N+3$.
\end{proof}

For $N=8$, Proposition~\ref{prop:nplus3} gives $n\ge11$ for a code with $d\ge3$ on which $T^{\otimes n}$ has a logical phase difference $1/8$.
This bound is tight.
We define
\begin{equation}
  \ket{u}\coloneqq\sum_{i=1}^{11}\ket{e_i},\qquad
  \ket{v}\coloneqq\sum_{i=1}^{11}\bigl(\ket{e_{i,i+1}}-\ket{e_{i,i+2}}\bigr),
\end{equation}
where $e_{i,k}$ is the bit string with ones at the qubits $i$ and $k$ modulo 11, and
\begin{equation}
  \ket{\bar0}\coloneqq\sqrt{\frac{7}{176}}\ket{u}+\sqrt{\frac{9}{352}}X^{\otimes11}\ket{v},\qquad
  \ket{\bar1}\coloneqq X^{\otimes11}\ket{\bar0}.
  \label{eq:eleven}
\end{equation}

We find that these states form an orthonormal basis of a code with $d=\dd=3$, on which $T^{\otimes11}$ acts as $e^{2\pi i/8}\diag(1,e^{2\pi i/8})$.
We can show by a direct computation that these states are orthonormal and satisfy the Knill--Laflamme conditions for all operators on at most two qubits, which gives $d\ge3$.
The operator
\begin{equation}
  E\coloneqq\ketbra{1_1}{1_1}\otimes\ketbra{1_2}{1_2}\otimes\ketbra{1_3}{1_3}
\end{equation}
is undetectable, since $\mel*{\bar0}{E}{\bar0}=117/352$ and $\mel*{\bar1}{E}{\bar1}=112/352$, and we obtain $d=\dd=3$.
Finally, the state $\ket*{\bar0}$ is a superposition of basis states $\ket{x}$ with $|x|\in\{1,9\}$, and the state $\ket*{\bar1}$ is a superposition of basis states $\ket{x}$ with $|x|\in\{2,10\}$, so that $T^{\otimes11}$ acts on them with eigenvalues $e^{2\pi i/8}$ and $e^{4\pi i/8}$ and gives a logical $T$ gate up to a phase.

We compare this code with the known code of Eq.~\eqref{eq:picode} with $N=8$, $M=3$, and $\ell=3$ on eleven qubits~\cite{KT2024,AAB2024}.
The logical phase difference of $T^{\otimes11}$ has magnitude $\|\delta\|=3/8$ on the known code and $\|\delta\|=1/8$ on the code of Eq.~\eqref{eq:eleven}.
The known code is therefore outside the assumption $\|\delta\|=1/8$ of Proposition~\ref{prop:nplus3}, and the tightness of the bound $n\ge11$ follows from the code of Eq.~\eqref{eq:eleven}.

\end{document}